\documentclass[a4paper,11pt]{article} 

\usepackage{graphicx} 
\usepackage{amsmath,amsfonts,amssymb,bm}
\usepackage{color}
\usepackage{epstopdf}
\usepackage{subfig} 
\usepackage[utf8]{inputenc}

\usepackage{microtype} 
\DisableLigatures{encoding = *, family = *}

\usepackage{ragged2e} 

\usepackage{fancyhdr}
\fancypagestyle{plain}{\pagestyle{fancy}} 

\usepackage{blindtext}

\usepackage[sort&compress,numbers]{natbib}
\usepackage{doi}
\usepackage{booktabs}

\usepackage{bm}
\usepackage{amsmath,amsfonts,amssymb}
\usepackage{comment}

\newcommand{\qva}{\bm{q}}
\newcommand{\qvb}{\bm{q^\prime}}
\newcommand{\qab}{\left(\qva,\qvb\right)}
\newcommand{\ra}{\bm{r}}
\newcommand{\rb}{\bm{r^\prime}}
\newcommand{\rva}{\bm{r_1}}
\newcommand{\rvb}{\bm{r_2}}
\newcommand{\rvc}{\bm{r_3}}
\newcommand{\rvd}{\bm{r_4}}
\newcommand{\rvm}{\bm{r_0}}
\newcommand{\rv}{\bm{\bar{r}}}

\newcommand{\tta}{\text{T}^{(1)}}
\newcommand{\ttb}{\text{T}^{(2)}}
\newcommand{\ttc}{\text{T}^{(3)}}
\newcommand{\ttm}{\text{T}^{(m)}}
\newcommand{\wwa}{\text{W}^{(1)}}
\newcommand{\wwb}{\text{W}^{(2)}}
\newcommand{\wwc}{\text{W}^{(3)}}
\newcommand{\wwd}{\text{W}^{(4)}}
\newcommand{\ww}{\text{W}^{(m)}}
\newcommand{\cca}{\text{C}^{(1)}}
\newcommand{\ccb}{\text{C}^{(2)}}
\newcommand{\ccc}{\text{C}^{(3)}}
\newcommand{\ccd}{\text{C}^{(4)}}
\newcommand{\cce}{\text{C}^{(5)}}
\newcommand{\cc}{\text{C}^{(m)}}

\newcommand{\bttm}{\text{\textbf{T}}^{(m)}}
\newcommand{\bww}{\text{\textbf{W}}^{(m)}}
\newcommand{\bcc}{\text{\textbf{C}}^{(m)}}
\newcommand{\btta}{\text{\textbf{T}}^{(1)}}
\newcommand{\bttb}{\text{\textbf{T}}^{(2)}}
\newcommand{\bttc}{\text{\textbf{T}}^{(3)}}
\newcommand{\bwwa}{\text{\textbf{W}}^{(1)}}
\newcommand{\bwwb}{\text{\textbf{W}}^{(2)}}
\newcommand{\bwwc}{\text{\textbf{W}}^{(3)}}
\newcommand{\bwwd}{\text{\textbf{W}}^{(4)}}
\newcommand{\bcca}{\text{\textbf{C}}^{(1)}}
\newcommand{\bccb}{\text{\textbf{C}}^{(2)}}
\newcommand{\bccc}{\text{\textbf{C}}^{(3)}}
\newcommand{\bccd}{\text{\textbf{C}}^{(4)}}
\newcommand{\bcce}{\text{\textbf{C}}^{(5)}}

\newcommand{\gam}[2]{\gamma^{(#1)}_{#2}}
\newcommand{\Gam}[2]{\Gamma^{(#1)}_{#2}}
\newcommand{\m}[1]{\mu^{(#1)}}
\newcommand{\var}[1]{\text{V}^{(#1)}}

\newcommand{\mmi}{\,\text{mm}^{-1}}

\newcommand{\mm}{\,\text{mm}}

\newcommand{\ms}{\,\text{ms}}

\newcommand{\bfq}{\bm{q}}
\newcommand{\bfqp}{\bm{q^\prime}}

\newcommand{\rve}{\bm{r}}
\newcommand{\rpr}{\bm{r^\prime}}

\newcommand{\expect}[1]{\left\langle #1 \right\rangle}

\def\tsc#1{\csdef{#1}{\textsc{\lowercase{#1}}\xspace}}
\tsc{WGM}
\tsc{QE}
\tsc{EP}
\tsc{PMS}
\tsc{BEC}
\tsc{DE}

\begin{document}
\let\WriteBookmarks\relax
\def\floatpagepagefraction{1}
\def\textpagefraction{.001}       
\title{tPROP: A tensor framework for propagator-sensitive diffusion MRI} 
\author{Alfredo Ordinola$^1$, Magnus Herberthson$^2$, and Evren \"Ozarslan$^{1,3\dagger}$\\ 
	{}\footnotesize\it {}$^1$Department of Biomedical Engineering, Linköping University, SE-581 85 Linköping, Sweden. \\
	{}\footnotesize\it {}$^2$Department of Mathematics, Linköping University, SE-581 83 Linköping, Sweden. \\
	{}\footnotesize\it {}$^3$Center for Medical Image Science and Visualization (CMIV), Linköping University, SE-581 83 Linköping, Sweden. \\
	\footnotesize\it  ${}^\dagger$E-mail: evren.ozarslan@liu.se} 
\date{}

\maketitle

\begin{abstract}
Diffusion magnetic resonance provides microstructural information by probing the motion of water molecules, but conventional diffusion-encoding methods generally yield indirect or ensemble-averaged representations of the diffusion propagator. A recently introduced propagator-sensitive encoding sequence, referred to here as PROP, can access the diffusion propagator directly and was shown to excel in the characterization of restricted diffusion. However, existing implementations of PROP have been primarily one-dimensional, limiting their ability to study anisotropic media. Here, we introduce tPROP, a multidimensional tensor framework for analyzing signals acquired with the general PROP waveform. By expanding the signal in two encoding vectors, tPROP yields second-, third-, and fourth-order tensors that, in isolated pores, correspond to moments of particle positions. We derive these tensors and introduce scalar invariants that capture their information independently of the coordinate system and can provide useful contrasts based on microstructural differences. For magnitude data, we estimate the second- and fourth-order tensors using weighted linear least squares and demonstrate the potential of the framework in an excised mouse spinal cord imaged with a low-field benchtop MRI system. Our findings suggest the feasibility of multidimensional tensor analysis of PROP signals and support further investigation of tPROP for characterizing anisotropic porous and biological media.\\[10pt]

\end{abstract}

\maketitle

\section{Introduction}

Diffusion magnetic resonance (dMR) provides non-invasive information about tissue and material microstructure by sensitizing the MR signal to the microscopic motion of water molecules. This motion is influenced by structural properties including compartment size, geometry, diffusivity, and spatial organization, and is described statistically by the diffusion propagator\cite{Grebenkov07}. Consequently, methods that access the propagator can provide information about restrictions and heterogeneity that is not directly available from conventional anatomical imaging.

\begin{figure}[t]
	\centering
	\includegraphics[width=0.4\textwidth]{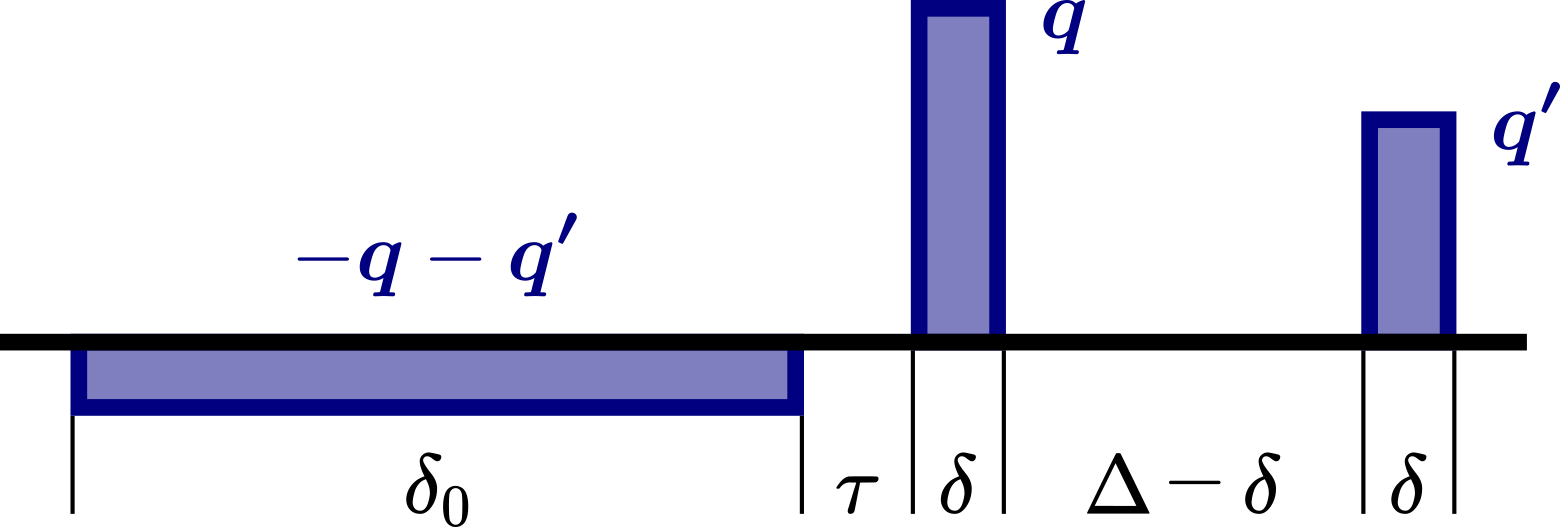}
	\caption{Effective gradient waveform capable of extracting the diffusion propagator\cite{Ozarslan23} for free and restricted diffusion.}
	\label{fig:seq}
\end{figure}

Numerous diffusion MR techniques have been proposed to estimate related representations of the propagator\cite{StejskalTanner65,Cory90,Telkki09,Han00,Laun11}. Most conventional methods encode the displacement accumulated between two effective observation times and therefore recover an ensemble-averaged propagator rather than the position-resolved propagator. Recently, a propagator-sensitive gradient waveform was introduced\cite{Ozarslan23} that can access the diffusion propagator directly under ideal restricted and free diffusion conditions; we refer to this approach as PROP. The corresponding effective gradient waveform (Fig.~\ref{fig:seq}) consists of an initial long gradient pulse followed by two narrow gradient pulses.

The diffusion propagator, $p(\rb\mid\ra,t)$, is the probability that a particle initially located at $\ra$ will be found at $\rb$ after the elapsed time $t$. With the gradient waveform in Fig.~\ref{fig:seq}, the particle's position $\ra$ and $\rb$ are encoded by the two narrow gradient pulses. This approach is particularly well suited to fully restricted compartments and information about pore size, geometry, and diffusion dynamics within compartments can be recovered directly from diffusion-weighted signals. Furthermore, PROP has been shown to characterize systems containing pores with varying sizes, shapes, and orientations by providing descriptive maps of pore dispersion\cite{Ozarslan23}.

So far, PROP has been investigated primarily using one-dimensional encoding\cite{Ordinola22ISMRM,Ordinola25ISMRM,Ordinola26}. Such measurements can characterize restriction along a given direction, but they cannot provide a coordinate-independent description of media whose geometry or transport properties vary with direction. This limitation is important in biological tissues and other structured porous materials, where anisotropy may arise from aligned compartments, elongated pores or spatially organized barriers. An initial multidimensional analysis of PROP data used a reduced sequence to estimate second-order tensors of mean positions\cite{Ordinola22ISMRMb}, but a general tensor representation of the full PROP signal has not yet been established.

Tensor representations provide a natural framework for multidimensional diffusion measurements. For example, diffusion tensor imaging (DTI) represents diffusion using a symmetric second-order tensor that provides information about apparent diffusivity, principal diffusion direction, and diffusion anisotropy\cite{Basser94,Basser96}, while diffusional kurtosis imaging (DKI) introduces a fourth-order tensor to characterize deviations from Gaussian  statistics\cite{Jensen05}. Multidimensional approaches such as q-space trajectory imaging (QTI) represent distributions of diffusion tensors through second- and fourth-order quantities\cite{Westin16}, and correlation tensor imaging (CTI) \cite{Henriques20} uses double diffusion encoding to distinguish contributions to diffusional kurtosis\cite{Paulsen15}. Although these frameworks also employ higher-order tensors, the tensors developed here represent a different physical object. They arise from an expansion of the PROP signal in two encoding vectors and, under the relevant ideal conditions, are related to moments of particle positions rather than to an apparent diffusion tensor, displacement kurtosis or a distribution of diffusion tensors.

In these tensor representations, it is often useful to derive scalar measures that are independent of the coordinate frame in which a tensor is expressed. These metrics, referred to as rotational invariants, are useful since the tensor components can change under rotation, while the underlying tissue properties they describe do not. For example in DTI, invariants such as mean diffusivity (MD) and fractional anisotropy (FA) are derived from the diffusion tensor's eigenvalues\cite{Basser96}, and more general trace, variance and entropy related invariants were later proposed for a higher order generalizations of DTI in\cite{Ozarslan05}. Metrics of mean, axial and radial kurtosis have also been derived from the kurtosis tensor in DKI\cite{Tabesh11}, and in QTI, invariants such as microscopic fractional anisotropy (\textmu FA) can be computed from the mean and covariance tensors\cite{Westin16}. When a physically preferred direction is available, such as a main fiber direction or orientation, similar strategies to the one explored in this paper have been followed to compute metrics such as the axial and radial diffusivities\cite{Song02}.

In this work, we introduce tPROP, a multidimensional tensor framework for signals acquired with the general PROP gradient waveform with low $q$-values. We first present the theoretical framework to derive second-, third- and fourth-order tensors from an expansion of the signal in the encoding vectors $\qva$ and $\qvb$, and establish their relationship to moments of particle positions under ideal conditions. We then formulate a weighted linear least-squares approach for estimating the second- and fourth-order tensors from magnitude data and define invariant scalar measures that characterize their properties. Furthermore, we demonstrate the framework using measurements of an excised mouse spinal cord acquired with a low-field benchtop MRI system and present and discuss the resulting findings.

\section{Theory and Methods}
We first derive a multidimensional tensor representation of the signal produced by propagator-sensitive diffusion encoding. We then formulate a reduced model for magnitude data, describe estimation of the second- and fourth-order tensor coefficients, and define scalar measures derived from the estimated tensors. Finally, we describe the pulse-sequence implementation, sampling protocol, image analysis, and proof-of-concept experiment in an excised mouse spinal cord.

\subsection{Signal expression and  physical interpretation}\label{sec:signalexpression}
The PROP gradient waveform shown in Fig.~\ref{fig:seq} comprises an initial long gradient pulse followed by two narrow pulses. Under ideal conditions (diffusion is occurring in a closed pore and the long pulse is very long), useful to physically interpret tensor components, the long pulse encodes a pore's center of mass and the two subsequent pulses encode instantaneous positions. For a reference system whose origin matches the center of mass, these positions are noted as $\ra$ and $\rb$. Let $\tilde{p}(\ra,\rb)=\tilde{p}(\ra)\tilde{p}(\rb\mid\ra)$, where $\tilde{p}(\rb\mid\ra)$ is the diffusion propagator shifted to a pore's center of mass, denoting the joint probability density of these positions. Note that we drop the time $t$ in the diffusion propagator definition but specify this is the leading time between narrow pulses. The normalized PROP signal is then\cite{Ozarslan23}
\begin{equation}
	\frac{S(\qva, \qvb)}{S_0}=E(\qva, \qvb)=  \int d\ra\int d\rb e^{-i(\ra\cdot\qva+\rb\cdot\qvb)} \tilde{p}(\ra) \tilde{p}(\rb\mid\ra), \label{eqMH:propsingle}
\end{equation}
where $S_0$ is the signal in the absence of diffusion encoding, including relaxation effects, $\qva$ and $\qvb$ are the encoding vectors related to the two narrow gradient pulses. The PROP signal at low $q$-values can be approximated by a number of tensors, yielding the following signal representation:

\begin{align}
    E\qab \approx\ & \exp\left( -\tta_{ij}q_i q_j-\ttb_{ij}q_i q'_j-\ttc_{ij}q'_i q'_j+\right.\notag\\
    &\qquad\quad i\wwa_{ijk}q_i q_j q_k+i\wwb_{ijk}q_i q_j q'_k+i\wwc_{ijk}q_i q'_j q'_k+i\wwd_{ijk}q'_i q'_j q'_k+\notag\\
    &\qquad\ \ \ \left.\cca_{ijkl} q_i q_j q_k q_l+\ccb_{ijkl}q_i q_j q_k q'_l+\ccc_{ijkl}q_i q_j q'_k q'_l+\ccd_{ijkl}q_i q'_j q'_k q'_l+\cce_{ijkl}q'_i q'_j q'_k q'_l \right) , \label{eqMH:sigexp}
\end{align}
where the tensors $\bttm$, $\bww$, and $\bcc$ are tensors of order two, three and four, respectively, and the Einstein summation convention is understood from here onward. These tensors are determined by identifying terms in the Taylor expansions of Eqs.~\eqref{eqMH:propsingle} and \eqref{eqMH:sigexp}.
The Taylor expansion of the signal in Eq.~\eqref{eqMH:propsingle} to the fourth order in $\qva$ and $\qvb$, and the expansion of Eq.~\ref{eqMH:sigexp} to second order in its tensor arguments yield quantities that can be matched to define the $\bttm$, $\bww$ and $\bcc$ tensors. For example, we identify the following second order terms 
\begin{align}
	\tta_{ij}=\ &\frac{1}{2}\int d\ra\int d\rb \ r_i r_j \tilde{p}(\ra) \tilde{p}(\rb\mid\ra)=\frac{1}{2}\langle r_i r_j \rangle\label{eqMH:t1}\\
	\ttb_{ij}=\ & \int d\ra\int d\rb \ r_i r'_j \tilde{p}(\ra) \tilde{p}(\rb\mid\ra)
    =\langle r_i r'_j \rangle \label{eqMH:t2} \\
	\ttc_{ij}=\ &\frac{1}{2}\int d\ra\int d\rb \ r'_i r'_j \tilde{p}(\ra) \tilde{p}(\rb\mid\ra)
    =\frac{1}{2}\langle r'_i r'_j \rangle \label{eqMH:t3}
\end{align}

By identifying higher order terms in a similar manner, we can write down the corresponding expressions for higher order tensors. However, the direct equivalency between tensor components and position moments is not valid for the fourth order components. In such quantities, there is an additional contribution of the second order terms. For example, the most complicated relation is found for $\ccc$ where we have:
\begin{equation}
    \ccc_{ijkl}=\frac{1}{4}\langle r_{i} r_j r'_k r'_{l} \rangle-\frac{1}{4}\ttb_{ik}\ttb_{jl}-\frac{1}{4}\ttb_{jk}\ttb_{il}-\tta_{ij}\ttc_{kl}.
\end{equation}
The complete term-by-term derivation is provided in Appendix~\ref{app:model}.

The encoding products of $\qva$ and $\qvb$ impose intrinsic index symmetries on several tensors. For instance, $\tta_{ij}=\frac{1}{2}\expect{r_i r_j}$ shows that $\btta$ is symmetric, giving it six degrees of freedom (DOF). On the other hand, there is no a priori such symmetry for $\ttb_{ij}=\expect{r_i r'_j}$, i.e., $\ttb$ has 9 DOF. Analogous intrinsic symmetries apply to the third- and fourth-order tensors according to the number and placement of repeated $\qva$ and $\qvb$ vectors. Without imposing additional physical assumptions, the full expansion contains 203 tensor coefficients: 21 second-order, 56 third-order, and 126 fourth-order coefficients. The degrees of freedom of the individual tensor families are summarized in Table~\ref{tabMH:DOF}.

\begin{table}[t] 
	\caption{List of degrees of freedom (DOF), i.e., unique tensor components, attainable via the tPROP framework.}\label{tab:dofs}
	\centering
	\begin{tabular}{ccc}
		\toprule
		Tensor & Order & \# DOF \\ \midrule
		$\btta$ & 2 & \multicolumn{1}{l}{6} \\
		$\bttb$ & 2 & \multicolumn{1}{l}{9} \\
		$\bttc$ & 2 & \multicolumn{1}{l}{6} \\
		$\bwwa$ & 3 & 10 \\
		$\bwwb$ & 3 & 18 \\
		$\bwwc$ & 3 & 18 \\
		$\bwwd$ & 3 & 10  \\
		$\bcca$ & 4 & \multicolumn{1}{r}{15} \\
		$\bccb$ & 4 & \multicolumn{1}{r}{30} \\
		$\bccc$ & 4 & \multicolumn{1}{r}{36} \\
		$\bccd$ & 4 & \multicolumn{1}{r}{30} \\
		$\bcce$ & 4 & \multicolumn{1}{r}{15}\\ \midrule
		& $\sum$ &\multicolumn{1}{c}{%
			\begin{tabular}{@{}l c r@{}}
				21 & 56 & 126
			\end{tabular}
		} \\ \bottomrule
	\end{tabular}\label{tabMH:DOF}
\end{table}

Additional relationships arise under ideal closed-pore conditions and considering the propagator's reciprocity. For example, under these considerations: $\btta=\bttc$ and $\bttb$ is symmetric, reducing the total number of second-order coefficients to 12. Corresponding reductions occur in the higher order tensors are derived and summarized in Appendix~\ref{app:simpl}.

\subsection{Magnitude-signal representation}
The complex phase of PROP measurements may contain diffusion-dependent information through the third-order tensor terms. Spatially varying background phase and other phase inconsistencies can, however, complicate direct estimation of these quantities. Therefore, the experimental analysis in this work uses the magnitude of the PROP signal:
\begin{align}
	|E\qab| \approx\ & \exp\left( -\tta_{ij} q_i q_j-\ttb_{ij} q_i q'_j-\ttc_{ij} q'_i q'_j+\right.\notag\\
	& \qquad\ \ \  \left.\cca_{ijkl} q_i q_j q_k q_l+\ccb_{ijkl} q_i q_j q_k q'_l+\ccc_{ijkl} q_i q_j q'_k q'_l+\ccd_{ijkl} q_i q'_j q'_k q'_l+\cce_{ijkl}q'_i q'_j q'_k q'_l \right). \label{eq:abssigexp}
\end{align}
This magnitude representation contains 21 second-order and 126 fourth-order tensor coefficients, reducing the total number of DOF to 147.

\subsection{Tensor estimation}\label{sec:pamest}
The relaxation- and diffusion-weighted signal measured follows: $S\qab = S_0 E\qab$, and for magnitude data:
\begin{equation}
	|S\qab| = S_0 |E\qab|. \label{eq:gensigexp2}
\end{equation}
Taking the natural logarithm gives a model that is linear with respect to the unknown tensor coefficients:
\begin{align}
	\log\left(|S\qab|\right) \approx &  \ \log\left(S_0\right)-\tta_{ij} q_i q_j-\ttb_{ij} q_i q'_j-\ttc_{ij} q'_i q'_j+\notag \\
    & \ \ \cca_{ijkl} q_i q_j q_k q_l+\ccb_{ijkl} q_i q_j q_k q'_l+\ccc_{ijkl} q_i q_j q'_k q'_l+\ccd_{ijkl} q_i q'_j q'_k q'_l+\cce_{ijkl}q'_i q'_j q'_k q'_l\label{eq:logsig}
\end{align}

For a total of M measurements with different combinations of $\qva$ and $\qvb$, Eq.~\eqref{eq:logsig} is written as
\begin{equation}
    \mathcal{Y}=\mathcal{X}\beta + \varepsilon,
\end{equation}
where $\mathcal{Y}=\left[\log{(|S_1|)}, ..., \log{(|S_m|)}, ..., \log{(|S_M|)}\right]^\top$, $\mathcal{X}$ is the design matrix determined by the experimental parameters, $\beta$ contains the 147 tensor coefficients and $\log{(S_0)}$, while $\varepsilon$ contains the regression residuals.

The design matrix necessary to estimate the components of all $\bttm$ and $\bcc$ tensors has the following structure:
\begin{align}\label{eq:dmat}
	\mathcal{X}=\left[\begin{array}{ccccccc}
		-{q_1}^2_x & -2{q_1}_x{q_1}_y & \cdots & {q_1}^4_x & 4{q_1}^3_x{q_1}_y & \cdots &  1  \\
		\vdots & \vdots & \vdots & \vdots & \vdots & \vdots & \vdots \\
		-{q_m}^2_x & -2{q_m}_x{q_m}_y & \cdots & {q_m}^4_x & 4{q_m}^3_x{q_m}_y & \cdots &  1 \\
		\vdots & \vdots & \vdots & \vdots & \vdots & \vdots & \vdots \\
		-{q_M}^2_x & -2{q_M}_x{q_M}_y & \cdots & {q_M}^4_x & 4{q_M}^3_x{q_M}_y & \cdots &  1
    \end{array}\right],
\end{align}

Numerical multiplicity factors in $\mathcal{X}$, such as the factor of two multiplying off-diagonal second-order terms, account for equivalent index permutations arising from the intrinsic tensor symmetries. The complete correspondence between the columns of $\mathcal{X}$, the fitted tensor coefficients, and their position-moment interpretations is provided in Appendix~\ref{app:terms}.

The coefficients were estimated voxelwise using weighted linear least squares:
\begin{eqnarray}
    \hat{\beta}_\text{WLS}=\left(\mathcal{X}^\top\,\mathcal{W}\,\mathcal{X}\right)^{-1}\,\mathcal{X}^\top\,\mathcal{W}\,\mathcal{Y}, \label{eq:WLS}
\end{eqnarray}
where $\mathcal{W}$ is the diagonal weight matrix composed of the $|S_m|^2$ signals, following the signal-dependent weighting strategy used for log-linear diffusion-tensor fitting\cite{Koay06}.

\subsection{Scalar measures derived from the tensors}\label{ssec:inv}

\subsubsection{Rotational invariants}\label{sssec:rinv}

Rotational invariants are scalar contractions whose values do not depend on the coordinate frame in which the tensor components are represented. For each second-order tensor $\ttm$, we can for example calculate its trace:
\begin{equation}
    \m{m}=\ttm_{ii} \label{eq:tr}
\end{equation}
and define an anisotropy measure
\begin{equation}
    \var{m}=\frac{3}{2}\left[1-\frac{1}{3}\frac{\left(\ttm_{ii}\right)^2}{\ttm_{ij} \ttm_{ij}}\right]. \label{eq:var}
\end{equation}

For a real symmetric second-order tensor, $\sqrt{\var{m}}$ has the same algebraic form as conventional fractional anisotropy\cite{Basser96}. However, the $\ttm$ tensors do not represent apparent diffusivity tensors, and $\sqrt{\var{m}}$ is consequently interpreted only as a normalized measure of tensor anisotropy.

Since $\bttb$ is generally non-symmetric, it can be decomposed into its symmetric part: $\text{T}^{(2)}_{(ij)}=\frac{1}{2}\left(\ttb_{ij}+\ttb_{ji}\right)$, and anti-symmetric part: $\text{T}^{(2)}_{[ij]}=\frac{1}{2}\left(\ttb_{ij}-\ttb_{ji}\right)$. Since the trace of $\text{\textbf{T}}^{(2,A)}$ is zero, $\m{2}$ may equally well be calculated from $\text{\textbf{T}}^{(2,S)}$. Consequently, we characterize the anti-symmetric tensor using its squared Frobenius norm:
\begin{equation}
    \|\text{\textbf{T}}^{(2,A)}\|^2=\text{T}^{(2,A)}_{ij}\,\text{T}^{(2,A)}_{ij}.
\end{equation}

For the fourth order tensors $\bcc$, complete traces can be taken in two different ways, and depending on the tensors' symmetries, these may give different results. With the symmetries at hand, only $\bccc$ can produce two different invariants by taking traces. Hence, we define
\begin{align}
    \gam{m}{}=\ &\cc_{iijj}, \quad m=1,2,3,4,5\label{eq:tr1} \\
    \gam{3}{2}=\ &\ccc_{ijij}. \label{eq:tr2}
\end{align}

\subsubsection{Axial and radial scalar contractions}
In addition to rotational invariants formed from each tensor alone, scalar contractions can be constructed relative to a known physical preferred direction $\hat{\bf{v}}$. In this work, the longitudinal axis of the spinal cord sample was aligned approximately with the scanner's $y$-axis. Therefore, we defined $\hat{\bf{y}}=(0,1,0)^\top$ as such a preferred direction, and obtained a series of $\hat{\bf{y}}$-invariants listed in Table~\ref{tab:pinv}.
\begin{table}[t] 
	\caption{List of $\hat{\bf{y}}$-invariants for second and fourth order tensors T and C, respectively. These metrics are derived considering $\hat y_i=(0,1,0)^\top$ as a preferred direction.}\label{tab:pinv}
	\centering
	\begin{tabular}{cc}
		\toprule
		Tensors & $\hat{\bf{y}}$-invariants\\
		\midrule
		$\tta$, $\ttb$, $\ttc$ & $\ttm_{22}$ \\
        & $\left(\ttm_{11}+\ttm_{33}\right)/2$ \\ \midrule
        $\cca$, \ldots $ \cce$ & $\Gam{m}{1}=\cc_{2222}$ \\
        & $\Gam{m}{2}=\left(\cc_{2211}+\cc_{2233}\right)/2$ \\
        & $\Gam{m}{3}=\left(\cc_{1111}+\cc_{1133}+\cc_{3311}+\cc_{3333}\right)/4$ \\ \midrule
        Additional for & $\Gam{m}{4}=\left(\cc_{1122}+\cc_{3322}\right)/2,\quad m=2,3,4$ \\
        $\ccb$, $\ccc$ and $\ccd$ & \\ \midrule
        Additional for & $\Gam{3}{5}=\left(\ccc_{2121}+\ccc_{2323}\right)/2$ \\
        $\ccc$ & $\Gam{3}{6}=\left(\ccc_{1111}+\ccc_{1313}+\ccc_{3131}+\ccc_{3333}\right)/4$ \\
		\bottomrule
	\end{tabular}
\end{table}
For second-order tensors, these new metrics resemble the axial and radial diffusivity computed from the diffusion tensor\cite{Song02}. The projection-based derivation of these measures for second and fourth-order tensors is provided in Appendix~\ref{app:pinv}.

\subsection{Pulse sequence implementation and data acquisition}

\begin{figure}[h!]
	\centering
	\includegraphics{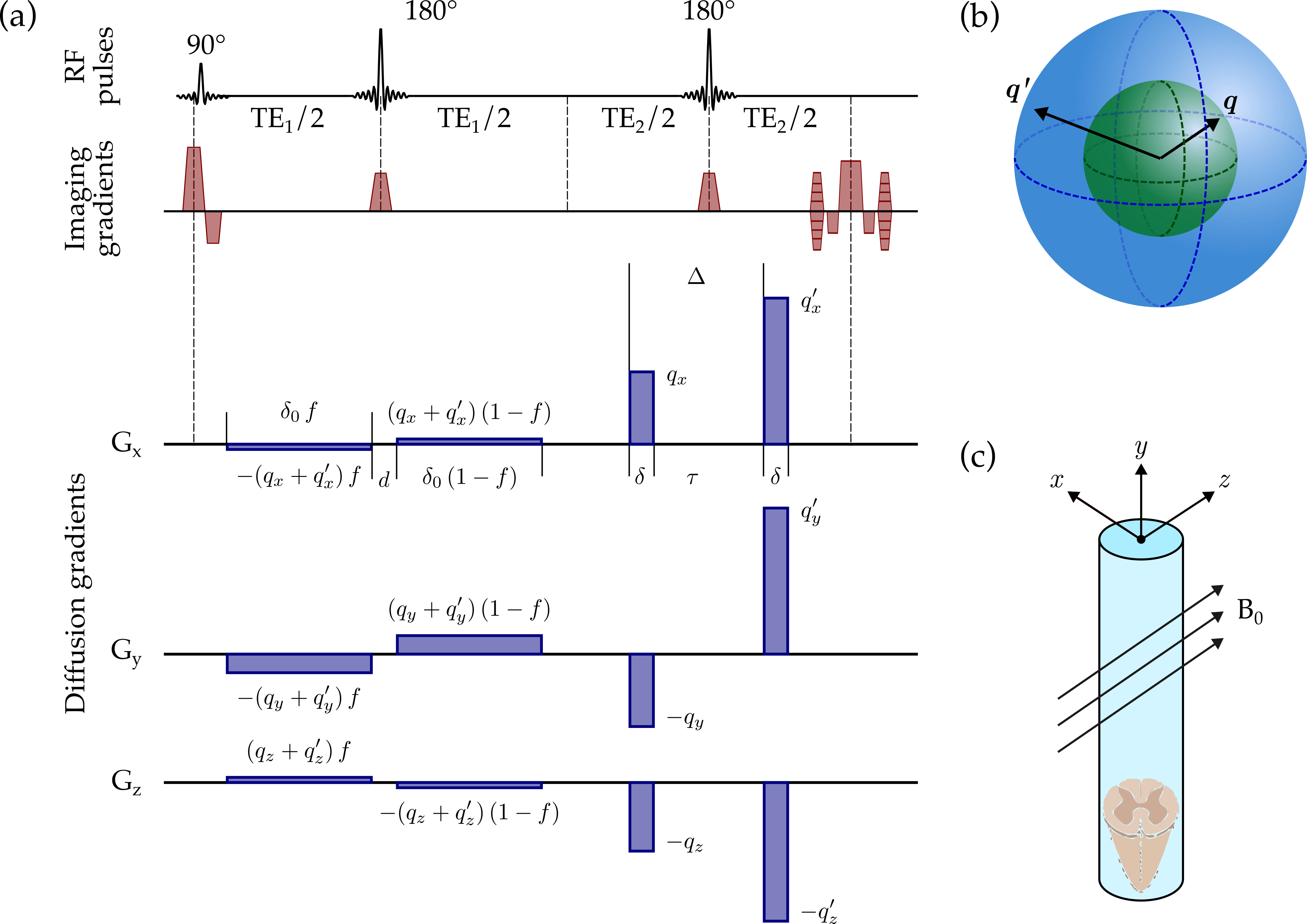}
	\caption{(a) The pulse sequence diagram of the sequence implemented on the benchtop MRI scanner employed to acquire the experimental data. The effective PROP waveform is obtained by reversing the polarity of the second and third diffusion gradient pulses (due to the 180$^\circ$ RF pulses). The long gradient pulse with total duration $\delta_0$ was split into two gradients surrounding a 180$^\circ$ RF pulse. The parameter $f$ controls the duration of each part of the gradient (separated by a time $d$), $\tau$ is the time between the long pulse and the first narrow pulse, $\delta$ is the length of the narrow pulses, and $\Delta$ is the leading time between such narrow pulses, traditionally referred to as the diffusion time. The effective echo time, i.e., the time between the excitation pulse and the echo affected by all gradient pulses of this sequence is TE$_1+$TE$_2$. In practice, all diffusion gradients were trapezoidal with a ramp-up time of 0.5\ms. (b) Illustration of the sampling scheme employed for the tPROP framework. This example depicts a waveform where $|\qvb|>|\qva|$. (c) Illustration of the spinal cord placement in the benchtop MRI scanner, whose bore is not aligned with the magnet's static field (B$_0$), taken to be the scanner's $y$-axis.}
	\label{fig:impseq}
\end{figure}

A multidimensional version of the PROP sequence was implemented on a 0.55$\,$T benchtop MRI system (\textit{PureDevices}, Rimpar, Germany). In this pulse sequence, illustrated in Fig.~\ref{fig:impseq}, the initial long gradient pulse was split around a refocusing pulse to reduce the effects of concomitant gradients fields\cite{Bernstein98}. Diffusion-weighted images were acquired from an excised mouse spinal cord sample obtained as part of an unrelated Huntington's disease study conducted in accordance with national and local ethical guidelines (ethical permit number 14741-2019).

A set of 17 unique directions (quasi-)uniformly distributed over a unit sphere was generated with the \texttt{SpherePoints} function in Mathematica (\textit{Wolfram Research}, Champaign, IL, USA). The magnitudes of $\qva$ and $\qvb$ were set to: $15.9$, $71.6$, or $81.2\mmi$, and all such combinations of $\qva$ and $\qvb$ were subject to $\|\qva\|+\|\qvb\|\leq152.8\mmi$. Combining the allowed magnitudes and directions yielded an initial set of 1734 encoding pairs, which was then reduced to a protocol of 250 measurements. The selection procedure ensured the resulting design matrix (Eq.~\eqref{eq:dmat}) had full rank and sought to minimize its condition number.

Timing parameters were set to $\delta_0=10\ms$, $f=0.5$, $d=1\ms$, $\tau=1\ms$, $\delta=2\ms$, and $\Delta=10\ms$. The echo time (TE) and repetition time (TR) were $27.2\ms$ and $400\ms$, respectively. Images were acquired with a field of view (FOV) of $5\times5\mm^2$ and a matrix size of $55\times55$, resulting in an in-plane voxel size of $0.09\times0.09\mm^2$. To improve the signal-to-noise ratio (SNR), the slice thickness was set to $3\mm$, and the complete acquisition protocol was repeated 72 times for averaging. No spatial smoothing was applied. The second- and fourth-order tensors were estimated following the scheme presented in Sec.~\ref{sec:pamest}. WLS was performed via the \texttt{lstsq} function in the \texttt{numpy} package.

In addition to the scalar measures introduced in Sec.~\ref{ssec:inv}, direction encoded color (DEC) maps\cite{Pajevic99} weighted by $\var{m}$ were computed for all second-order tensors.

\section{Results}

\begin{figure}
	\centering
	\includegraphics[width=0.5\textwidth]{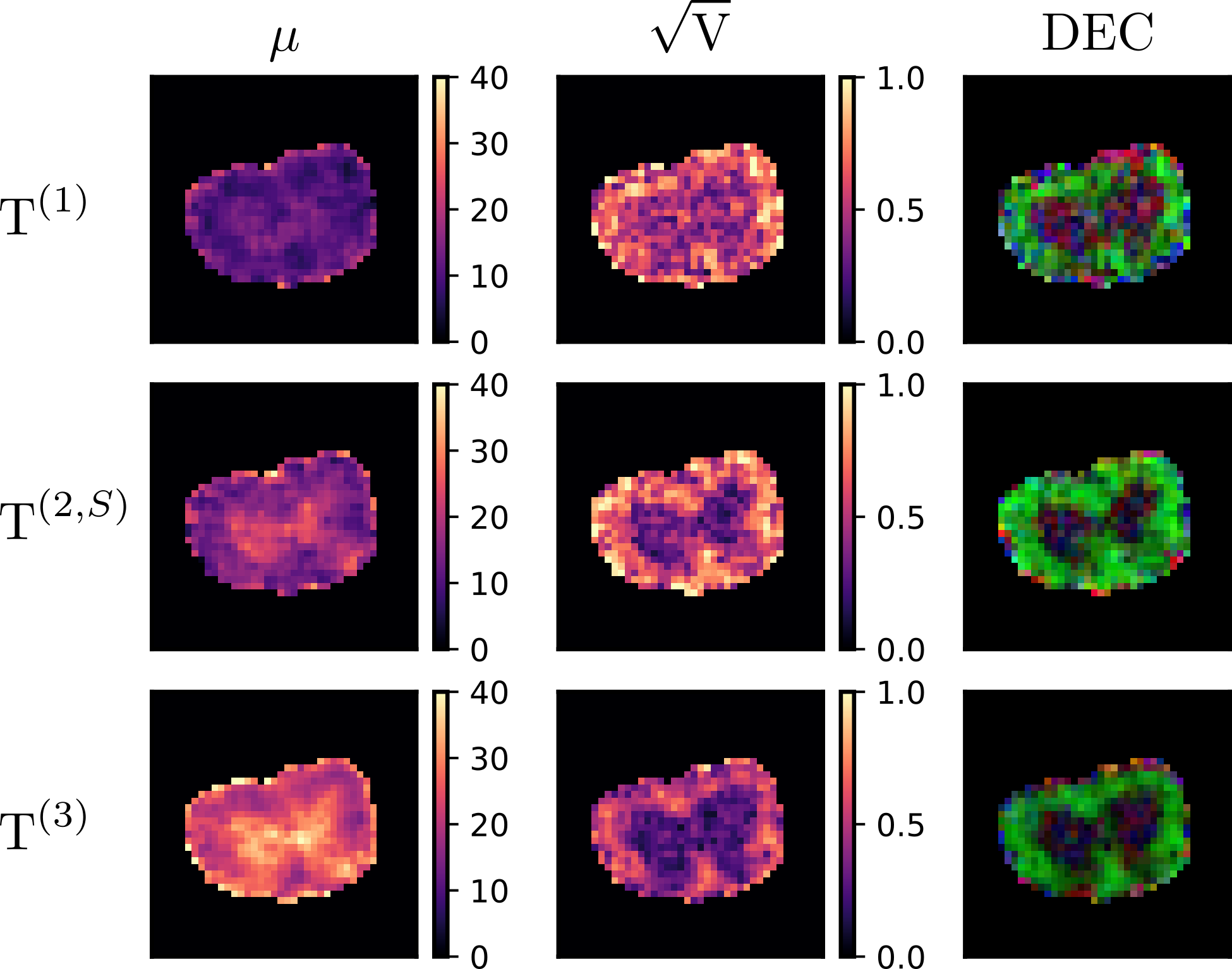}
	\caption{$\mu$, and $\sqrt{\text{V}}$ invariants and DEC map (from left to right) calculated from the second order tensors $\btta$, $\bttb$, and $\bttc$ (from top to bottom). $\ttb$ enhances the variance of eigenvalues (anisotropy) but is fairly noisy, $\bttc$ is much less noisy than the other two maps. All three tensors show the expected values in $\mu$: featuring higher values in GM than in WM, and for DEC maps: featuring mainly green voxels for WM, corresponding the through-slice ($y$-axis) direction, and both red and blue voxels for GM. Note that the DEC maps were weighted with the V maps to focus on the voxels with considerable anisotropy values.}
	\label{fig:t123}
\end{figure}

Invariant maps of the second order tensors are presented in Fig.~\ref{fig:t123}. We show $\sqrt{\text{V}}$ rather than $\text{V}$ since it has the same algebraic form as the FA of DTI (Sec.~\ref{sssec:rinv}). For all three tensors, the trace ($\mu$) consistently shows lower values in white matter (WM) than in gray matter (GM), while $\sqrt{\text{V}}$ maps show the opposite trend. Moreover, the DEC map shows predominantly green voxels in WM, consistent with the through-slice ($y$-axis) direction). Such results are expected as it is well known that WM fibers exhibit anisotropic diffusion, i.e., free diffusion along the fibers and restricted diffusion across them, supporting the results obtained with tPROP. We also observe differences between the tensors. First, $\btta$ is most sensitive to noise, followed by $\bttb$. This tensor also increases $\sqrt{\text{V}}$ values in both tissues (approximately 0.69 in WM vs 0.41 in GM), while still maintaining the contrast, and increases differences in $\mu$. $\bttc$ is visibly less noisy and gives overall smaller $\sqrt{\text{V}}$ values (approximately 0.53 vs 0.27).

\begin{figure}[t]
	\centering
	\includegraphics[width=0.5\textwidth]{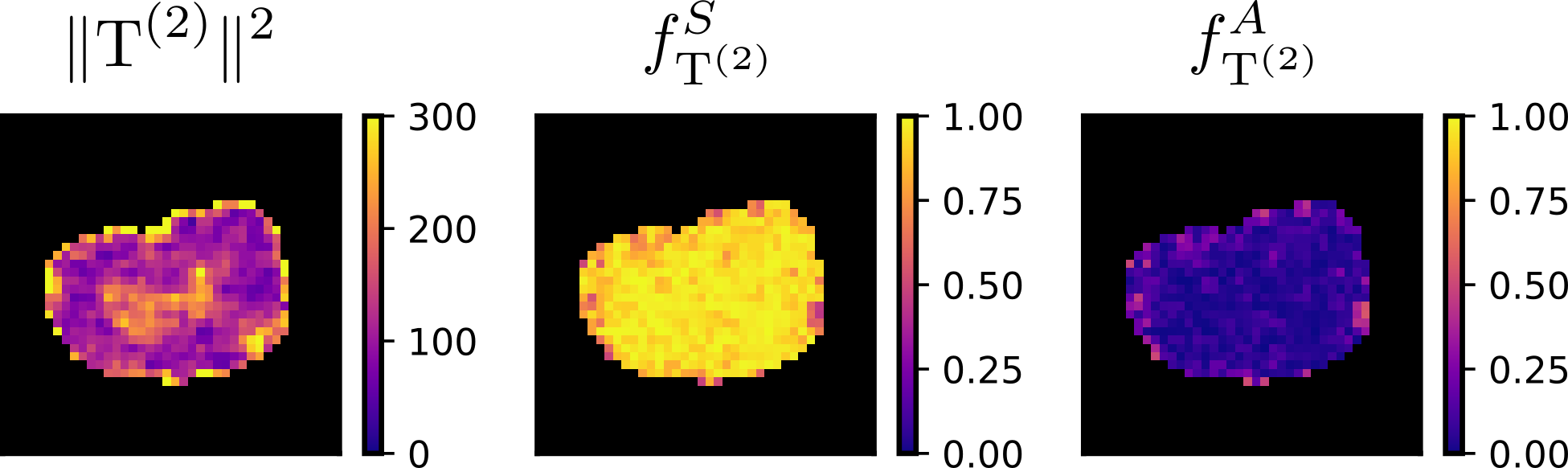}
	\caption{Squared norm of the $\ttb$ tensor and fractions of its symmetric (middle) and anti-symmetric (right) parts. Fractions are calculated as $f_{\bttb}^S=\frac{\|\text{\textbf{T}}^{(2,S)}\|^2}{\|\text{\textbf{T}}^{(2)}\|^2}$ and $f_{\bttb}^A=\frac{\|\text{\textbf{T}}^{(2,A)}\|^2}{\|\text{\textbf{T}}^{(2)}\|^2}$, so that $f_{\bttb}^S+f_{\bttb}^A=1$. }
	\label{fig:t2norm}
\end{figure}

A comparison between the squared norm of the symmetric and anti-symmetric parts of the $\bttb$ relative to the squared norm of the full tensor is presented in Fig.~\ref{fig:t2norm}. The estimated tensor $\bttb$ is dominated by its symmetric part, constituting approximately 91\% of its total squared-norm. This ratio is fairly uniform across the sample, showing no major distinction between WM and GM.

\begin{figure}[b!]
	\centering
	\includegraphics[width=0.36\textwidth]{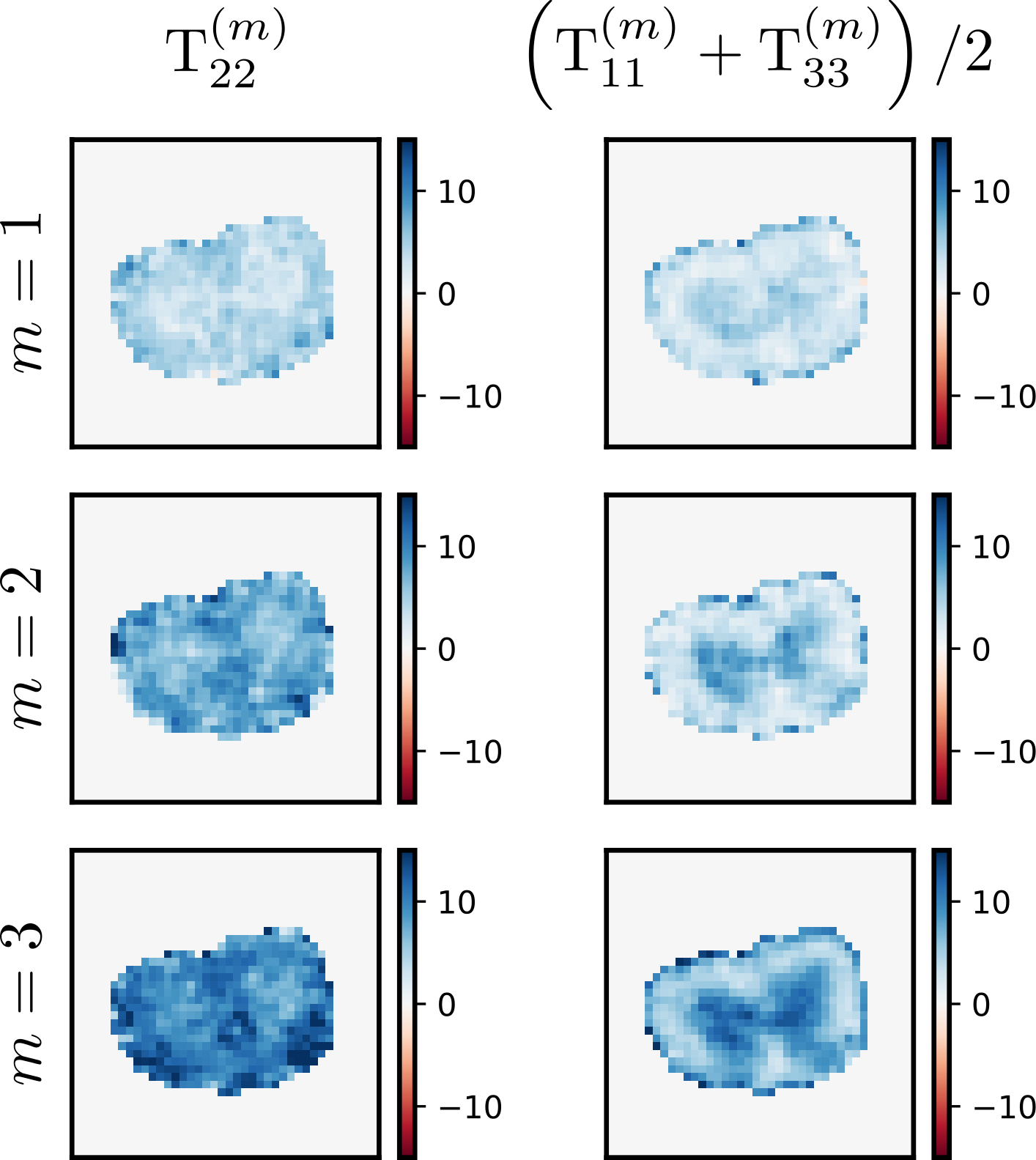}
	\caption{$\hat{\bf{y}}$-invariants, $\ttm_{22}$ (left) and $\left(\ttm_{11}+\ttm_{33}\right)/2$ (right) of second order tensors: $\btta$, $\bttb$ and $\bttc$ (from top to bottom).}
	\label{fig:tpinv}
\end{figure}

Fig.~\ref{fig:tpinv} shows the $\hat{\bf{y}}$-invariants of the $\bttm$ tensors. Here we observe that for all tensors, the $\ttm_{22}$ maps exceed $\left(\ttm_{11}+\ttm_{33}\right)/2$ in WM voxels. This follows what is shown in the DEC maps in Fig.\ref{fig:t123}, i.e., the main diffusion direction in this tissue coincides with the preferred directions $\hat{\bf{y}}$. In GM, the two invariants are similar in magnitude for $\bttb$ and $\bttc$, but for $\btta$, $\tta_{22}$ values are smaller than $\left(\tta_{11}+\tta_{33}\right)/2$.

\begin{figure}[t]
	\centering
	\includegraphics[width=\textwidth]{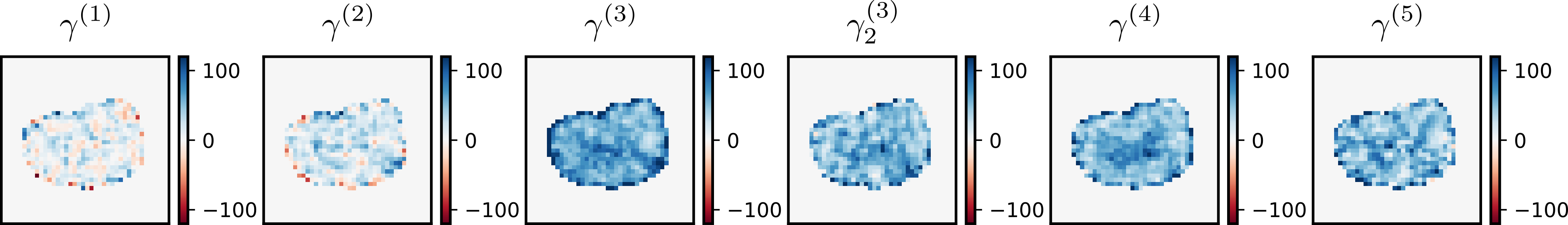}
	\caption{$\gamma$ and $\gamma_2$ (for $\bccc$) invariants calculated from the fourth-order tensors: $\bcca$, $\bccb$, $\bccc$, $\bccd$, and $\bcce$ (from left to right).}
	\label{fig:cinv}
\end{figure}

Invariants of the fourth-order tensors ($\gamma$ and $\gamma_2$) are presented in Fig.~\ref{fig:cinv}. For $\gamma^{(4)}$, WM voxels show similar or slightly smaller values, as expected for structures with restriction in a given direction. On the other hand, $\gamma^{(1)}$, $\gamma^{(2)}$, $\gamma^{(3)}$ and $\gamma^{(5)}$ show no major difference between tissues. As expected from their different symmetries, $\gamma^{(3)}$ and $\gamma_2^{(3)}$ maps are not equal. The first quantity features larger values than the second one, however tissue contrast is similar between the two.

\begin{figure}[b!]
	\centering
	\includegraphics[width=0.5\textwidth]{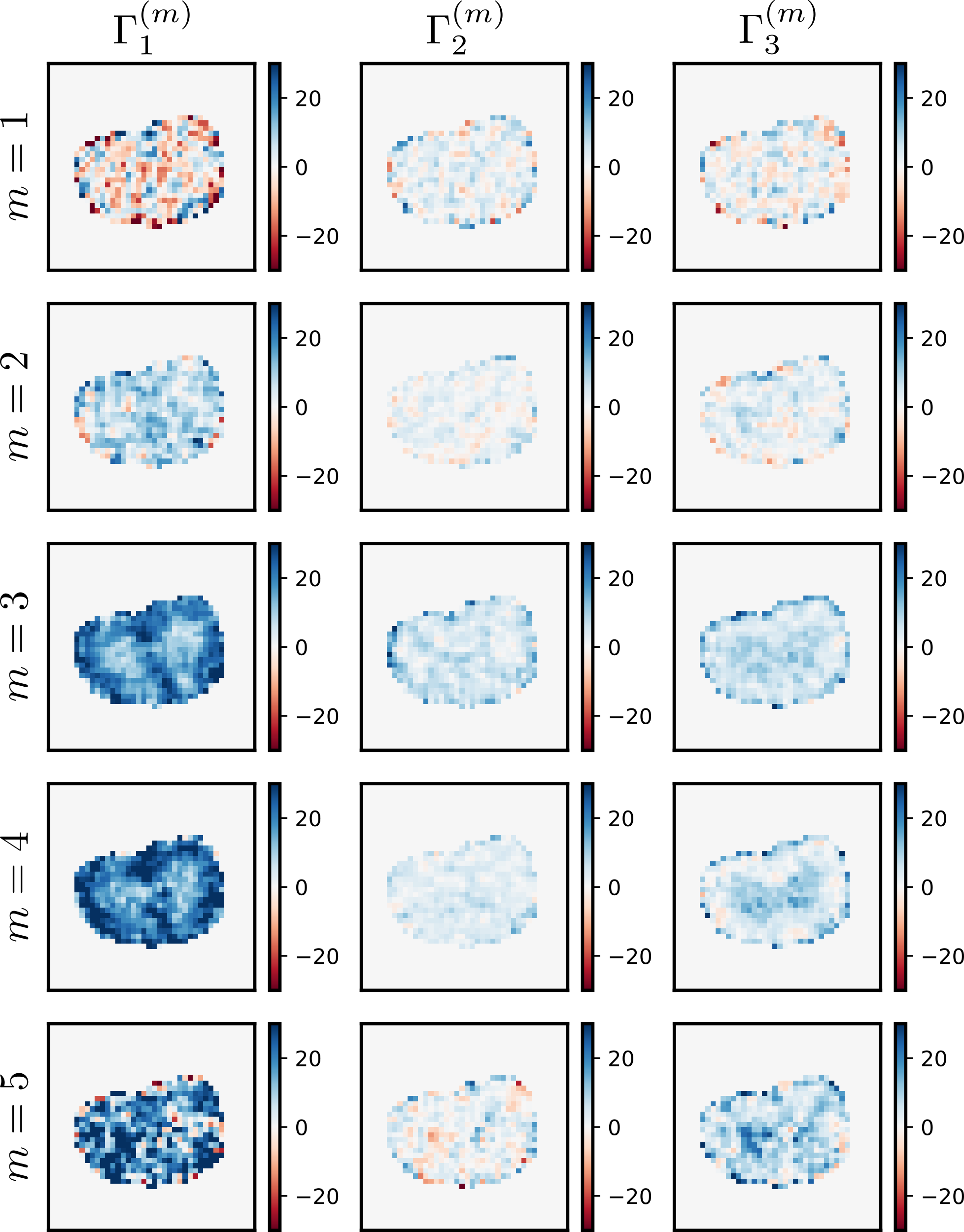}
	\caption{$\hat{\bf{y}}$-invariants common to all $\bcc$ fourth order tensors: $\Gam{m}{1}$ (left), $\Gam{m}{2}$ (middle), and $\Gam{m}{3}$ (right).}
	\label{fig:cpinv1}
\end{figure}

\begin{figure}[h]
	\centering
	\includegraphics[width=0.5\textwidth]{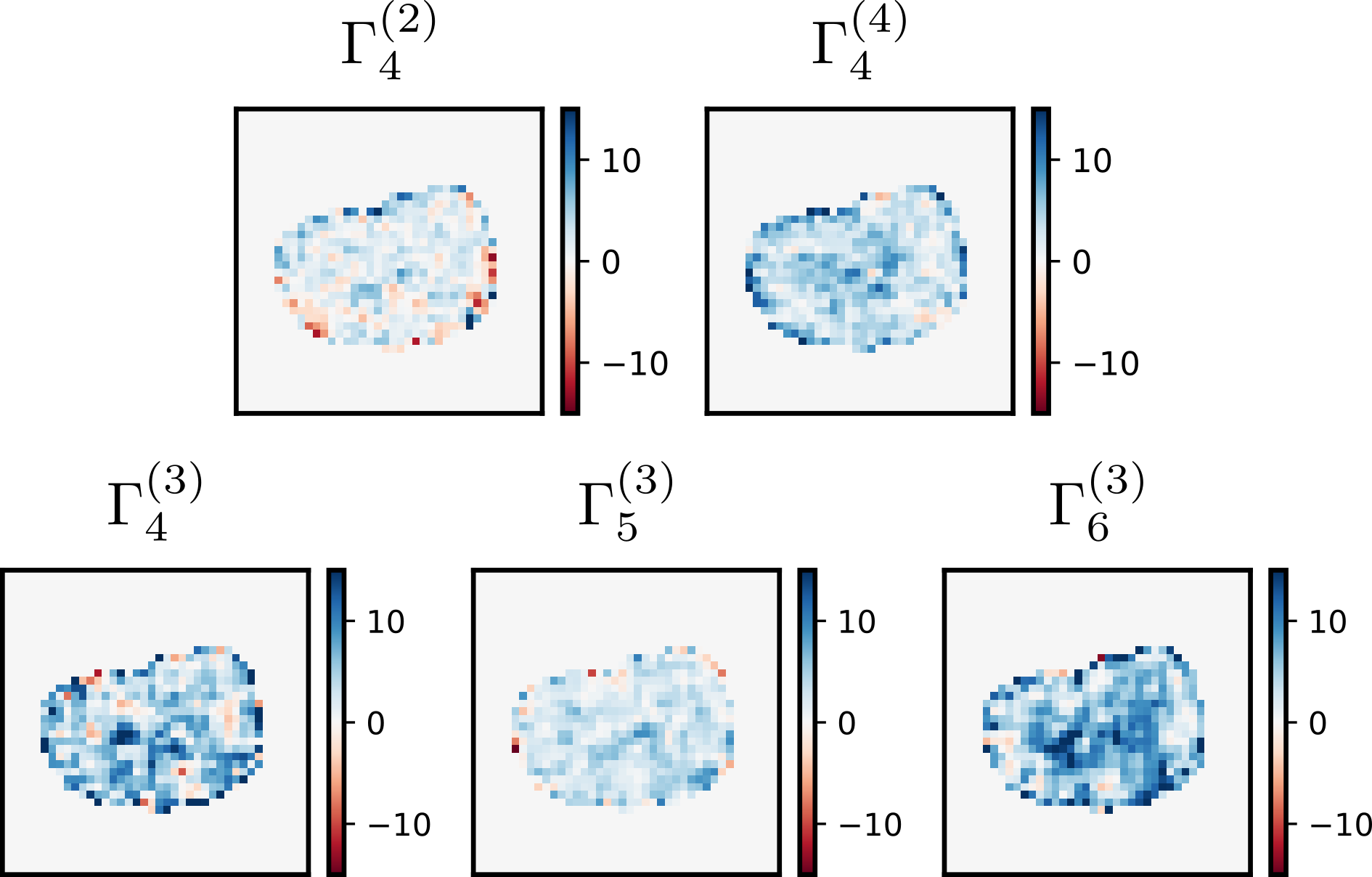}
	\caption{$\hat{\bf{y}}$-invariants exclusive to $\bccb$ (top left), $\bccc$ (bottom row), and $\bccd$ (top right).}
	\label{fig:cpinv2}
\end{figure}

Finally, the $\hat{\bf{y}}$-invariants of the $\bcc$ tensors are shown in Figs.~\ref{fig:cpinv1} and \ref{fig:cpinv2}. Maps involving the preferred direction ($\Gamma_{2}$), have larger values across WM, especially values computed from $\bccc$ and $\bccd$, while maps with only orthogonal directions (e.g., $\Gamma_{3}$) show different values between tissues. This is consistent with WM fiber organization, components projected onto the $xz$ plane show smaller amplitudes in WM than in GM. The additional $\hat{\bf{y}}$-invariants exclusive to the tensors with fewer symmetries ($\bccb$, $\bccc$ and $\bccd$) show different contrasts from the previous metrics but they are more sensitive to noise. Most maps show no consistent contrast between tissues, except for $\Gam{3}{5}$ 
which faintly shows smaller values for WM than GM.


\section{Discussion}

\subsection{On the acquisition protocol}

The acquisition protocol was designed to balance acquisition time, sphere coverage, $q$-space coverage, and most importantly, the stability of the WLS regression. However, it was not optimized to enhance sensitivity to any particular tensor or sets of tensors. Only 17 independent directions were included, none of which was aligned along or perpendicular to the expected WM fiber direction. Adding such encoding directions would likely improve sensitivity to the anisotropy in WM and therefore enhance the contrast of $\sqrt{\text{V}}$ maps computed from $\btta$ and $\bttc$. Nevertheless, even with this somewhat suboptimal protocol $\bttb$ yields a $\sqrt{\text{V}}$ map with very large contrast between WM (anisotropic) and GM (isotropic at the voxel level).

Furthermore, we opted to mainly acquire data from a general PROP waveform, and thus actively chose to not acquire data from some special cases of the PROP waveform. For example, had we included antipodal directions, and for matching magnitudes of encoding vectors, i.e., $\qvb=-\qva$, the gradient waveform would have reduced to the traditional Stejskal-Tanner sequence\cite{StejskalTanner65}. Parallel directions and the equal magnitudes, i.e., $\qvb=\qva$, yields the rPROP waveform\cite{Ordinola26}. An additional special case, either $\qva=0$ or $\qvb=0$, yields the pore space imaging (PSI) sequence introduced by Laun and colleagues\cite{Laun11,Laun12}. In the reduced protocol used in this work, only 5 rPROP measurements were included; no other special case was acquired. Using a protocol similar to the one in\cite{Moss25}, which incorporates all three special cases but in the context of double diffusion encoding\cite{Cory90b}, would have enabled us to compute traditional DTI and rPROP metrics on the same tissue and voxels, and provide a direct benchmark against the corresponding tPROP tensors without requiring additional measurements. Whether such an alternative protocol is suitable for the estimation of tPROP tensors (i.e., its design matrix has full rank) on its own, or if it requires additional measurements with the general PROP waveform, it is an interesting alternative to explore in future studies.

\subsection{On the results}

Regarding the results obtained for second-order tensors, the $\sqrt{\var{2}}$ map shown in Fig.~\ref{fig:t123} shows overall larger values across the sample while maintaining the WM/GM contrast. For non-symmetric tensors, V can theoretically exceed 1 (following Eq.~\eqref{eq:var}), however the estimates of $\bttb$ tensors throughout the whole sample yield mostly symmetric tensors (Fig.~\ref{fig:t2norm}). This suggests that the $\bttb$ tensor naturally enhances our anisotropy metric even for a protocol not optimized for this purpose. 

In Appendix~\ref{app:simpl} we show that different simplifications are possible when diffusion takes place in fully restricted compartments (pores). Clearly, the spinal cord studied in this work is not such a sample, and therefore assumptions such as the symmetry of $\bttb$ and $\btta=\bttc$ cannot be made. While such assumptions would simplify the estimations, quantifying deviations from these conditions could also provide additional information. Fig.~\ref{fig:t2norm} shows that $\bttb$ across the spinal cord sample is mainly, but not purely, symmetric which is consistent with neither WM and GM being fully restricted. This is expected for GM, which contains multiple compartments, including neurites, soma and extracellular space, only some of which can be considered restricted compartments (albeit with different length scales) without a single preferred direction. For WM, the fiber cylinder-like geometry could fulfill the restricted compartment condition across fibers, however the finite pulses, diffusion time used here, and possible water exchange, may have also contributed to the asymmetric component of $\bttb$.

Similar comparisons can be made with $\btta$ and $\bttc$. For free diffusion, the position correlations are defined by the standard deviation of a Gaussian distribution which grows with time. Therefore the components of $\bttc$ should be larger than the ones in $\btta$. This is confirmed in Fig.~\ref{fig:tpinv}, where $\bttc_{22}>\btta_{22}$, which is consistent with free motion along $y$. The second $\hat{\bf{y}}$-invariant ,$\left(\ttm_{11}+\ttm_{33}\right)/2$, shows the same pattern in Fig.~\ref{fig:tpinv}, but with a smaller increment in WM voxels, again consistent with this tissue's microstructure.

Regarding the use of $\hat{\bf{y}}$-invariants, for $\btta$ and $\bttc$ (and $\bttb$ when symmetry conditions are fulfilled) it is possible to alternatively obtain similar (if not equivalent) information from the tensors' eigenvalues. The largest and smallest of which could give parallel and orthogonal measures analogous to $\ttm_{22}$ and $\left(\ttm_{11}+\ttm_{33}\right)/2$. The same analysis is not straightforward for fourth-order tensors with different symmetries, and therefore we use $\hat{\bf{y}}$-invariants throughout this work for consistency, since they are simple sums of tensor components and remain interpretable.

Fourth-order tensor invariants (Figs.~\ref{fig:cinv}-\ref{fig:cpinv2}) show a reduced tissue contrast compared to second-order tensors, except those computed from $\bccc$ and $\bccd$. $\gam{4}{}$ showed the largest contrast between tissues among all common invariant maps, while $\gam{1}{}$ and $\gam{5}{}$ showed little to no tissue contrast. These results suggest that traces of fourth-order tensors encoding correlations of mainly a single position are not highly sensitive to changes in diffusivity due to, e.g., anisotropy.

The $\hat{\bf{y}}$-invariants provide additional information consistent with the expected microstructure of the studied sample. For example, $\Gam{m}{1}$ for $\ccc$ and $\ccd$ has larger values in WM than GM, given that the preferred direction of diffusion in WM is $y$. This trend is lost when the $y$ direction is not considered ($\Gam{m}{3}$), where we observe the expected fibrous microstructure pattern (WM$<$GM) in $\ccc$ and $\ccd$.

The $\hat{\bf{y}}$-invariants exclusive to $\bccb$, $\bccc$, and $\bccd$, differ from their counterparts in Fig.~\ref{fig:cpinv1}, which confirms that these tensors effectively have fewer symmetries. Despite increasing the complexity of the model and risk of ill-conditioning (via over-parametrization), maps like 
$\Gam{3}{6}$ show some WM/GM contrast, suggesting they encode tissue specific characteristics.

Additional comparisons between invariants can be made but are only meaningful between quantities that feature similar $\qva$ and $\qvb$ terms. These are: $\bcca$ with $\bcce$, and $\bccb$ with $\bccd$ ($\bccc$ is unique since it has a balanced combination of both encoding vectors). As expected for free diffusion, and by the same arguments presented for second-order tensors, tensors encoded predominantly with $\qvb$ show larger values, i.e., $\Gam{5}{1}>\Gam{1}{1}$ and $\Gam{4}{1}>\Gam{2}{1}$.

For both tensors encoded with predominantly $\qva$, i.e., $\bcca$ and $\bccb$, $\gamma$ and most $\hat{\bf{y}}$-invariant maps are much lower than for other tensors and lack any significant contrast between tissues. We speculate that this is due to what was previously discussed for $\btta$. Fourth-order moments are proportional to $t^2$ for free diffusion, and given the short $\tau$ (1 ms) applied after the long gradient pulse ($\delta_0$), whose main effect is a shift of the diffusion reference frame (see Appendix~\ref{app:model}), low amplitudes are expected. Invariants computed from the other fourth-order tensors (especially $\bccc$ and $\bccd$) show various and interpretable tissue-dependent contrasts.
Finally, we also note that all comparisons above are qualitative (contrast between WM and GM regions); no confidence intervals, ROI-based statistical tests, or repeated-measure variance estimates are reported here. Such analyses and an assessment of test-retest reliability is an important step for future quantitative validation of these metrics, but are out of the scope of this study.

\subsection{Extensions}

In contrast to traditional and more advanced diffusion encoding strategies\cite{StejskalTanner65,Stepisnik81,Basser94,Westin16,Chakwizira23}, the PROP gradient waveform is not symmetric in time, i.e., there is no time $\kappa\in[0,\text{TE}]$ for which $g_\text{PROP}(t)=-g_\text{PROP}(t-\kappa)$. This enables phase content of the PROP signal to carry diffusion encoded information, which our framework models via third-order tensors $\bww$. Such information has, for example, been shown to characterize asymmetric pores\cite{Laun12}. In this study we chose to disregard this by modeling magnitude data, and thus studying the third order tensors accessible with tPROP is a natural extension to explore in future studies.

\subsection{Limitations}

All experiments in this work were performed with a low-field (0.55 T) benchtop MR scanner. Given the lower magnetic field of this system relative to conventional clinical (1.5 T - 3 T) and pre-clinical (3 T - 14 T) magnets, the SNR of the acquired images is limited. This required multiple repetitions of the protocol (72) to obtain the results reported. Furthermore, the 10 mm bore of this MR system limits the samples that can be studied, excluding in-vivo measurements from this study. However, the reduced size allows very large gradients (up to 1.5 T/m) over a small volume without excessive power consumption or cooling demands, which we argue outweigh these limitations, especially for developing advanced diffusion encoding measurements with narrow gradient pulses.

A limitation of the PROP sequence employed is the longer TE required, due to the initial gradient pulse ($\delta_0$), compared to traditional Stejskal Tanner sequences. The duration of $\delta_0$ is critical for studying porous media, as it encodes the center of mass of pores\cite{Ozarslan23}. Reducing it can jeopardize the physical meaning of the resulting metrics, i.e., the equivalencies between tensors and moments of position (see Appendix~\ref{app:model} and \ref{app:terms}). This restricts our method to systems with sufficiently long T$_2$ relaxation times to avoid low SNRs. Furthermore, in traditional spin-echo measurements, a longer TE implies longer acquisition times which could limit tPROP's clinical applications. However, diffusion-weighted sequences are commonly paired with echo-planar imaging (EPI)\cite{Palombo26}, and so only the initial diffusion-encoding block (not the EPI readout) would contribute to the acquisition time, reducing the impact of the PROP sequence on the total acquisition time of the tPROP protocol.

Finally, we emphasize that this work is presented as the introduction of theoretical and methodological aspects of tPROP, not as a method ready for medical application. That translation would require further validation, including in-vivo and ex-vivo measurements\cite{Schilling25,Jelescu25}. Furthermore, our experimental demonstration is based on a single spinal cord sample and a single acquisition protocol, with no replicates nor test-retest assessment. Validation across multiple specimens is needed before the observed contrasts can be properly generalized. Therefore, we limit our claims regarding the spinal cord measurements to comparisons with the sample's known microstructure and expected responses. A rigorous experimental validation of the correspondence between tPROP maps and porous media or tissue microstructure is still pending, but is the natural next step for future works.

\section{Conclusion}

In this work we introduced tPROP, a new acquisition and  analysis framework which models diffusion-weighted signals by employing second-, third- and fourth-order tensors. We derived these tensors in a general scenario and show that, under ideal conditions and for closed pores, they correspond to second-, third-, and fourth-order moments of particles' position, which can provide important insights on the microstructure of complex porous media. For magnitude data, we present a sampling protocol and a straightforward method to estimate second- and fourth-order tensors via weighted least squares. We also presented various rotational invariants that could provide new image contrasts.
To test the viability of tPROP, we applied it to an excised mouse spinal cord, whose relatively simple organization provides an expectation with which the various maps calculated from second- and fourth-order tensors were qualitatively compared and interpreted. We emphasize that this study focuses on the introduction of tPROP's theoretical formulation, together with an initial proof-of-concept, which is feasible to demonstrate  on a low-field benchtop MR system.

In conclusion, we propose tPROP as a novel acquisition and analysis framework for studying the microstructure of complex, especially porous, media. 

\clearpage

\appendix
\section*{Appendices}

\section{Correspondence of signal expressions} \label{app:model}
\renewcommand{\theequation}{\arabic{equation}a}
\setcounter{equation}{0}
To explicitly show the correspondence between the signal model presented in Eq.~\eqref{eqMH:sigexp} and the signal obtained from the PROP sequence in Eq.~\eqref{eqMH:propsingle}, we present the derivation of the latter expression. For the PROP sequence (shown in Fig.~\ref{fig:seq}), the beginning and end of the long pulse ($\delta_0$) coincide with positions $\rva$ and $\rvb$, respectively; and the second and third pulses encode the positions $\rvc$ and $\rvd$, respectively. The first pulse encodes the average (or mean) position, $\rv$, the particle acquires during the pulse. Assuming that the second and third pulses are of infinitesimal duration, the PROP signal can be expressed by \cite{Ozarslan22ARXIVdemystifying}

\begin{align}
	E(\qva, \qvb)=\int d\rva\int d\rvb\int d\rv\int d\rvc\int d\rvd e^{i(\qva+\qvb)\cdot\rv}B(\rv\mid\rva,\rvb)  p(\rvb\mid\rva)p(\rva) e^{-i\rvc\cdot\qva}p(\rvc\mid\rvb) \nonumber \\ e^{-i\rvd\cdot\qvb}p(\rvd\mid\rvc) \ , \label{eq:propsig}
\end{align}
where $B(\rv\mid\rva,\rvb)$ is the function that gives the probability for a particle to acquire the mean position $\rv$ during a time $\delta_0$ given that it starts and ends its trajectory in $\rva$ and $\rvb$, respectively; $p(\rvb\mid\rva)$ is the conditional probability that a particle ends up in $\rvb$ after a time $\delta_0$ given it started at $\rva$; $p(\rva)$ is the probability there is a particle at $\rva$ to begin with; $p(\rvc\mid\rvb)$ is the conditional probability that a particle ends up in $\rvc$ after a time $\tau$ given it started at $\rvb$; and $p(\rvd\mid\rvc)$ is the conditional probability that a particle ends up in $\rvd$ after a time $\Delta$ given it started at $\rvc$.
\begin{align}
	E\qab= \int d\rva\int d\rvb\int d\rv\int d\rvc\int d\rvd e^{-i[\qva\cdot(\rvc-\rv)+\qvb\cdot(\rvd-\rv)]}B(\rv\mid\rva,\rvb)p(\rvb\mid\rva)p(\rva) \nonumber \\ p(\rvc\mid\rvb)p(\rvd\mid\rvc) \ .\label{eq:propsig2}
\end{align}
We show how further assumptions reduce Eq.~\eqref{eq:propsig2} and can simplify interpretations and make direct comparisons between tensor components and physically relevant quantities. Starting off with: \textbf{{(Ai) diffusion takes place in a closed pore}}. From this, $p(\rva)$ is uniform and thus takes the constant value $1/v$ inside the pore, where $v$ is the total volume of the pore. Now, if we further assume that \textbf{{(Aii) the first pulse is long}} enough so that particles travel the whole pore multiple times,
the function $B(\rv\mid\rva,\rvb)$ reduces to the Dirac-delta function $\delta(\rv-\rvm)$, where $\rvm$ is the center of mass of the closed pore. It also follows that $p(\rvb\mid\rva)=p(\rvb)$, which is uniform and takes the value $1/v$ in the pore. The integral of the remaining expression over $\rv$ is essentially a shift of the mean position $\rv$ to $\rvm$. We are left with the following expression \cite{Ozarslan23}:
\begin{align}
	E\qab=& \int d\rvb\int d\rvc\int d\rvd e^{-i[\qva\cdot(\rvc-\rvm)+\qvb\cdot(\rvd-\rvm)]} p(\rvc\mid\rvb)p(\rvb)p(\rvd\mid\rvc)  \nonumber \\
	=& \int d\rvc\int d\rvd e^{-i[\qva\cdot(\rvc-\rvm)+\qvb\cdot(\rvd-\rvm)]} p(\rvc)p(\rvd\mid\rvc)  \nonumber \\
	=& \int d\rve\int d\rpr e^{-i(\ra\cdot\qva+\rb\cdot\qvb)} \tilde{p}(\rve)\tilde{p}(\rpr\mid\rve) \ , \label{eq:f1p}
\end{align}
where the $\rve$ and $\rpr$ coordinates denote positions with respect to the pore's center of mass ($\rve=\rvc-\rvm$ and $\rpr=\rvd-\rvm$); and the tilde ($\tilde{\quad}$) distributions follow: $\tilde{p}(\rve)=p(\rve+\rvm)$, and $\tilde{p}(\rpr\mid\rve)=p(\rpr+\rvm\mid\rve+\rvm)$. For easier reference below, we repeat Eq.~\eqref{eqMH:propsingle}
\begin{equation}
    E(\qva, \qvb)=\int d\ra\int d\rb e^{-i(\ra\cdot\qva+\rb\cdot\qvb)} \tilde{p}(\ra) \tilde{p}(\rb|\ra) \ , \label{eq:appprop}
\end{equation}
and Eq.~\eqref{eqMH:sigexp} from the main article:
\begin{align}
    E\qab \approx\ & \exp\left( -\tta_{ij}q_i q_j-\ttb_{ij}q_i q'_j-\ttc_{ij}q'_i q'_j+\right.\notag\\
    &\qquad\quad i\wwa_{ijk}q_i q_j q_k+i\wwb_{ijk}q_i q_j q'_k+i\wwc_{ijk}q_i q'_j q'_k+i\wwd_{ijk}q'_i q'_j q'_k+\notag\\
    &\qquad\ \ \ \left.\cca_{ijkl} q_i q_j q_k q_l+\ccb_{ijkl}q_i q_j q_k q'_l+\ccc_{ijkl}q_i q_j q'_k q'_l+\ccd_{ijkl}q_i q'_j q'_k q'_l+\cce_{ijkl}q'_i q'_j q'_k q'_l \right)  \label{eq:appsmod}
\end{align}
From the Taylor expansion of the $\exp\left[-i(\ra\cdot\qva+\rb\cdot\qvb)\right]$ term in Eq.~\eqref{eq:appprop}, we find
\begin{align}
	E(\qva, \qvb) \approx \int d\ra\int d\rb \left[1-\frac{(\ra\cdot\qva+\rb\cdot\qvb)^2}{2}+\frac{i(\ra\cdot\qva+\rb\cdot\qvb)^3}{6}+\frac{(\ra\cdot\qva+\rb\cdot\qvb)^4}{24}+\mathrm{H.O.T.}\right] \nonumber \\ 
	\tilde{p}(\ra) \tilde{p}(\rb\mid\ra) \ , \label{eq:EsexpaB}
\end{align}
where H.O.T. stands for higher order terms. From the Taylor expansion of Eq.~\eqref{eq:appsmod} we similarly find
\begin{align}
		E\qab \approx\ &1-\tta_{ij}q_i q_j-\ttb_{ij}q_i q'_j-\ttc_{ij}q'_i q'_j+\notag\\
		& i\wwa_{ijk}q_i q_j q_k+i\wwb_{ijk}q_i q_j q'_k+i\wwc_{ijk}q_i q'_j q'_k+i\wwd_{ijk}q'_i q'_j q'_k+\notag\\
		& \cca_{ijkl} q_i q_j q_k q_l+\ccb_{ijkl}q_i q_j q_k q'_l+\ccc_{ijkl}q_i q_j q'_k q'_l+\ccd_{ijkl}q_i q'_j q'_k q'_l+\cce_{ijkl}q'_i q'_j q'_k q'_l\notag+\\
		& \frac{1}{2}\left(\tta_{ij}q_i q_j + \ttb_{ij}q_i q'_j + \ttc_{ij}q'_i q'_j\right)^2+ \mathrm{H.O.T.} \label{eq:Emodel2B}
\end{align}
We can now start making direct comparisons between same order terms in Eqs.~\eqref{eq:appprop} and \eqref{eq:Emodel2B} to obtain formal definitions of the components of all tensors $\bttm$, $\bww$, and $\bcc$.

\subsection{Second order terms}
For the second order term in Eq.~\eqref{eq:EsexpaB} we find (ignoring the sign):
\begin{equation}
    \frac{1}{2}(\ra \cdot \qva+\rb\cdot \qvb)^2=\frac{1}{2}r_ir_j q_i q_j+r_ir'_j q_i q'_j+\frac{1}{2}r'_i r'_j q'_i q'_j \notag
\end{equation}
and by a direct comparison with Eq.~\eqref{eq:Emodel2B} we find that
\begin{align}
    \tta_{ij}=\ &\frac{1}{2} \int d\ra\int d\rb r_i r_j \tilde{p}(\ra) \tilde{p}(\rb\mid\ra)= \frac{1}{2} \expect{r_i r_j } \\
    \ttb_{ij}=\ &\int d\ra\int d\rb r_i r'_j \tilde{p}(\ra) \tilde{p}(\rb\mid\ra) = \expect{r_i r'_j} \\
    \ttc_{ij}=\ &\frac{1}{2}\int d\ra\int d\rb r'_i r'_j \tilde{p}(\ra) \tilde{p}(\rb\mid\ra) = \frac{1}{2}\expect{r'_i r'_j}.
\end{align}
In index-free notation, we can also write
$$
\btta=\frac{1}{2}\expect{\ra\otimes\ra}, \quad
\bttb=\expect{\ra\otimes\rb}, \quad 
\bttc=\frac{1}{2}\expect{\rb\otimes\rb}
$$
where $\otimes$ is the tensor product operation.
\subsection{Third order terms}
For the third order terms in Eq.~\eqref{eq:EsexpaB} we get, apart from the imaginary constant $i$,
\begin{equation}
    \frac{1}{6}(\ra \cdot \qva+\rb\cdot \qvb)^3=
    \frac{1}{6} r_i r_j r_k q_i q_j q_k
    +\frac{1}{2} r_i r_j r'_k q_i q_j q'_k 
    + \frac{1}{2} r_i r'_j r'_k q_i q'_j q'_k
    +\frac{1}{6} r'_i r'_j r'_k q'_i q'_j q'_k \notag
\end{equation}
Again, we can compare with Eq.~\eqref{eq:Emodel2B} to find
\begin{align}
    \wwa_{ijk}=\ &\frac{1}{6} \int d\ra\int d\rb r_i r_j r_k \tilde{p}(\ra) \tilde{p}(\rb\mid\ra) = \frac{1}{6}\expect{r_i r_j r_k} \\
    \wwb_{ijk}=\ &\frac{1}{2} \int d\ra\int d\rb r_i r_j r'_k \tilde{p}(\ra) \tilde{p}(\rb\mid\ra) =\frac{1}{2}\expect{r_i r_j r'_k}, \\
    \wwc_{ijk}=\ &\frac{1}{2}\int d\ra\int d\rb r_i r'_j r'_k \tilde{p}(\ra) \tilde{p}(\rb\mid\ra) =\frac{1}{2}\expect{r_i r'_j r'_k}, \\
    \wwd_{ijk}=\ &\frac{1}{6}\int d\ra\int d\rb r'_i r'_j r'_k \tilde{p}(\ra) \tilde{p}(\rb\mid\ra) =\frac{1}{6}\expect{r'_i r'_j r'_k}
\end{align}

And in index-free notation:
$$
\bwwa=\frac{1}{6}\expect{ \ra \otimes \ra \otimes \ra}, \quad
\bwwb=\frac{1}{2}\expect{ \ra \otimes \ra \otimes \rb}, \quad
\bwwc=\frac{1}{2}\expect{ \ra \otimes \rb \otimes \rb}, \quad
\bwwd=\frac{1}{6}\expect{ \rb \otimes \rb \otimes \rb}.
$$
\subsection{Fourth order terms}
The fourth order terms in Eq.~\eqref{eq:EsexpaB} are:
\begin{align}
        \frac{1}{24}(\ra \cdot \qva+\rb\cdot \qvb)^4
		=\ &\frac{1}{24} r_i r_j r_k r_l q_i q_j q_k q_l
		+\frac{1}{6} r_i r_j r_k r'_m q_i q_j q_k q'_l+ \frac{1}{4} r_i r_j r'_k r'_l q_i q_j q'_k q'_l+\notag\\
		&\frac{1}{6} r_i r'_j r'_k r'_l q_i q'_j q'_k q'_l+\frac{1}{24} r'_i r'_j r'_k r'_l q'_i q'_j q'_k q'_l. \label{eq:q4}
\end{align}
It is not possible to make direct comparisons between the fourth order tensors $\bcc$ in Eq.~\eqref{eq:Emodel2B} and terms in Eq.~\eqref{eq:q4} due to the occurrence of products of second order tensors $\bttm$. This is the case since different $\bcc$ tensors and different products of $\ttm$ tensors are encoded with the same $\qva$ and $\qvb$ combinations. For example, both $\bcca$ and $\left[\btta\right]^2$ share $\qva\qva\qva\qva$ encoding quantities. To properly group terms together, we first need to expand the quadratic term in Eq.~\eqref{eq:Emodel2B} as follows:

\begin{align}
    \frac{1}{2}\left(\tta_{ij}q_i q_j + \ttb_{ij}q_i q'_j + \ttc_{ij}q'_i q'_j\right)^2
    =\ &\frac{1}{2}\left(\tta_{ij}q_i q_j\right)^2+\frac{1}{2}\left(\ttb_{ij}q_i q'_j\right)^2+\notag \\
    &\frac{1}{2}\left(\ttc_{ij}q'_i q'_j\right)^2 + \left(\tta_{ij}q_i q_j\right)\left(\ttb_{kl}q_k q'_l\right)+\notag \\
    &\left(\tta_{ij} q_i q_j\right)\left(\ttc_{kl} q'_k q'_l\right)+\left(\ttb_{ij} q_i q'_j\right)\left(\ttc_{kl} q'_k q'_l\right). \label{eq:T2}
\end{align}
We can now group the terms after powers of $\qva$ and $\qvb$ to find the fourth order tensors we are after.
Starting with $\qva \qva \qva \qva$, we compare Eqs.~\eqref{eq:Emodel2B}, \eqref{eq:q4} and \eqref{eq:T2}:
\begin{align}
    &\cca_{ijkl} q_i q_j q_k q_l+\frac{1}{2}\left(\tta_{ij}q_i q_j\right)^2= \frac{1}{24}\expect{r_i r_j r_k r_l} q_i q_j q_k q_l \notag \\
    &\cca_{ijkl} q_i q_j q_k q_l=\frac{1}{24}\expect{r_i r_j r_k r_l} q_i q_j q_k q_l-\frac{1}{2}\left(\tta_{ij}\tta_{kl}q_i q_j q_k q_l\right)
\end{align}
Considering that the tensor $q_i q_j q_k q_l$ is symmetric, it encodes only the symmetric part of $\cca_{ijkl}$ and $\tta_{ij}\tta_{kl}$, so that:
\begin{equation}
    \cca_{ijkl}= \frac{1}{24}\expect{r_{i} r_j r_k r_{l}}
    -\frac{1}{2}\tta_{(ij} \tta_{kl)}
    = \frac{1}{24}\expect{r_{i} r_j r_k r_{l} }
    -\frac{1}{8}\expect{r_{(i} r_j } \expect{r_k r_{l)}}
\end{equation}
where the parenthesis surrounding indices indicate the tensors have been symmetrized over said indices.
For $\qva\qva\qva\qvb$, we start by selecting the appropriate terms, i.e.,
\begin{equation}
    \ccb_{ijkl} q_i q_j q_k q'_l+\left(\tta_{ij} q_i q_j\right)\left(\ttb_{kl}q_k q'_l\right)=
    \frac{1}{6}\expect{r_i r_j r_k r'_l} q_i q_j q_k q'_l \notag
\end{equation}
which leads to
\begin{equation}
    \ccb_{ijkl}= \frac{1}{6}\expect{r_{i} r_j r_{k} r'_l }
-\tta_{(ij} \ttb_{k)l} = \frac{1}{6}\expect{r_{i} r_j r_{k} r'_l } - \frac{1}{2}\expect{r_{(i} r_j } \expect{r_{k)} r'_l}
\end{equation}

For $\qva\qva\qvb\qvb$, the order in which $\qva$ and $\qvb$ becomes crucial. We find
\begin{equation}
    \ccc_{ijkl} q_i q_j q'_k q'_l+\frac{1}{2}\left(\ttb_{ij} q_i q'_j\right)\left(\ttb_{kl} q_k q'_l\right)+\left(\tta_{ij} q_i q_j\right)\left(\ttc_{ij} q'_i q'_j\right)
    =\frac{1}{4}\expect{ r_i r_j r'_k r'_l } q_i q_j q'_k q'_l. \notag
\end{equation}

In terms of components, we look at the second term in the left hand side. Apart from a factor $1/2$, we have
\begin{equation}
    \ttb_{ij} q_i q'_j \ttb_{kl} q_k q'_l
=\ttb_{ij}\ttb_{kl} q_i q'_j q_k q'_l
=\ttb_{ij}\ttb_{kl} q_i q_k q'_j q'_l
=\ttb_{ik}\ttb_{jl} q_i q_j q'_k q'_l \notag
\end{equation}

Noting the index ordering and also the symmetries, we have
\begin{equation}
   \ccc_{ijkl}=\frac{1}{4}\langle r_{i} r_j r'_k r'_{l} \rangle-\frac{1}{4}\ttb_{ik}\ttb_{jl}-\frac{1}{4}\ttb_{jk}\ttb_{il}-\tta_{ij}\ttc_{kl}.
\end{equation}
For $\bfq \bfqp \bfqp \bfqp$, the vectors $\bfq$ and $\bfqp$ are ordered to our advantage, so that
\begin{equation}
    \ccd_{ijkl}q_i q'_j q'_k q'_l+\left(\ttb_{ij} q_i q'_j\right)\left(\ttc_{kl} q'_k q'_l\right)=
    \frac{1}{6}\expect{r_i r'_j r'_k r'_l } q_i q'_j q'_k q'_l \notag
\end{equation}
which can be written as
\begin{equation}
    \ccd_{ijkl}=\frac{1}{6}\expect{r_i r'_{j} r'_k r'_{l}}
-\ttb_{i(j}\ttc_{kl)} = \frac{1}{6}\expect{r_i r'_{j} r'_k r'_{l} } - \frac{1}{2}\expect{r_i r'_{(j} } \expect{r'_k r'_{l)}}
\end{equation}
Finally, for $\qvb \qvb \qvb \qvb$ we readily find
\begin{align}
    &\cce_{ijkl} q'_i q'_j q'_k q'_l+\frac{1}{2}\left(\ttc_{ij} q'_i q'_j\right)^2=\frac{1}{24}\expect{r'_i r'_j r'_k r'_l} q'_i q'_j q'_k q'_l \notag \\
    &\cce_{ijkl} q'_i q'_j q'_k q'_l=\frac{1}{24}\expect{r'_i r'_j r'_k r'_l} q'_i q'_j q'_k q'_l-\frac{1}{2}\left(\ttc_{ij}\ttc_{kl}q'_i q'_j q'_k q'_l\right)
\end{align}
which is written similarly to $\cca$ as:
\begin{equation}
    \cce_{ijkl}= \frac{1}{24}\expect{r'_{i} r'_j r'_k r'_{l}}
    -\frac{1}{2}\ttc_{(ij} \ttc_{kl)}
    = \frac{1}{24}\expect{r'_{i} r'_j r'_k r'_{l}}
    -\frac{1}{8}\expect{r'_{(i} r'_j } \expect{r'_k r'_{l)}}
\end{equation}

\section{Simplifications for closed pores} \label{app:simpl}
\renewcommand{\thetable}{\arabic{table}B}
\setcounter{table}{0}
\renewcommand{\theequation}{\arabic{equation}b}
\setcounter{equation}{0}

We can perform additional simplifications to the previous tensors if we consider that the system to be studied is a closed pore. Recalling Eq.~\eqref{eq:f1p}:
\begin{equation}
    \tta_{ij}=\frac{1}{2}\int d\ra\int d\rb r_i r_j \tilde{p}(\rve)\tilde{p}(\rpr|\rve) \label{eq:appt1}
\end{equation}
For diffusion in a closed pore, $\tilde{p}(\rve)$ is constant with value $1/v$, and considering the reciprocity of the propagator in the absence of external forces, i.e., $\tilde{p}(\rpr|\rve)= \tilde{p}(\rve|\rpr)$, we can rewrite the Eq.~\eqref{eq:appt1} as follows:
\begin{align}
	\tta_{ij} =\ & \frac{1}{2v} \int d\rve\int d\rpr r_i r_j\tilde{p}(\rve|\rpr) \notag \\
	=\ & \frac{1}{2v} \int d\rpr\int d\rve r'_i r'_j\,\tilde{p}(\rpr|\rve) = \ttc_{ij} \notag
\end{align}
Note that in the second line of the previous derivation, we just performed a change of integration variables $\rve\leftrightarrow\rpr$. This shows that $\btta=\bttc$. In a similar fashion, we can show that $\bttb$ is actually symmetric under these assumptions:
\begin{align}
	\ttb_{ij} =\ & \int d\ra\int d\rb r_i r'_j \tilde{p}(\rve) \tilde{p}(\rpr|\rve)\notag \\
    =\ &  \frac{1}{v} \int d\rve\int d\rpr r_i r'_j \tilde{p}(\rpr|\rve) \notag \\
	=\ &  \frac{1}{v} \int d\rpr\int d\rve r'_i r_j \,\tilde{p}(\rve|\rpr)=\ttb_{ji}  \notag
\end{align}
Therefore, the unique components of $\bttm$ tensors reduce to only 12 (6 from $\btta$, or $\bttc$, and 6 from $\bttb$). The same procedure can be done for the higher order tensors $\bww$ and $\bcc$. For third order tensors: $\bwwa = \bwwd$ (yielding 10 unique terms), and $\bwwb=\bwwc$ (yielding 18 unique terms), resulting in only 28 unique components. Finally, for the fourth order tensors: $\bcca = \bcce$ (yielding 15 unique terms), and $\bccb = \bccd$ (yielding 30 unique terms). $\bccc$ does not experience any changes, resulting in a total of 81 unique components from fourth order tensors. To summarize, the list of unique terms obtained in samples only featuring diffusion within enclosed pores is shown in Table~\ref{tab:appdofs}.
\begin{table}[t!] 
	\caption{List of degrees of freedom (DOF), i.e., unique tensor components, attainable via the tPROP framework in a closed pore system.}\label{tab:appdofs}
	\centering
	\begin{tabular}{ccc}
		\toprule
		Tensor & Order & \# DOF \\ \midrule
		$\btta=\bttc$ & 2 & \multicolumn{1}{l}{6} \\
		$\bttb$ & 2 & \multicolumn{1}{l}{6} \\
		$\bwwa=\bwwd$ & 3 & 10 \\
		$\bwwb=\bwwc$ & 3 & 18 \\
		$\bcca=\bcce$ & 4 & \multicolumn{1}{r}{15} \\
		$\bccb=\bccd$ & 4 & \multicolumn{1}{r}{30} \\
		$\bccc$ & 4 & \multicolumn{1}{r}{36} \\ \midrule
		& $\sum$ &\multicolumn{1}{c}{%
			\begin{tabular}{@{}l c r@{}}
				12 & 28 & 81
			\end{tabular}
		} \\ \bottomrule
	\end{tabular}
\end{table}

\section{Explicit tensor terms' correspondence to position moments} \label{app:terms}
\renewcommand{\theequation}{\arabic{equation}c}
\setcounter{equation}{0}
For a system featuring only restricted diffusion within a compartment, i.e., a pore, the tensors introduced in the main article correspond to different position moments. In this appendix, we list all of these quantities, their corresponding encoding quantities, i.e., the combination of $\qva$ and $\qvb$ that encode each moment; and the corresponding unknown parameter $m$ which make up the $\beta$ vector estimated via Eq.~\eqref{eq:WLS} of the main article.

Note the following: (i) here we present the full list of terms without considering additional symmetries presented in Appendix~\ref{app:simpl}; and (ii) the order of $m$ parameters follows the estimation algorithm implemented in Python for this article.
\subsection{Second order tensors $\ttm$}
For $\tta$ we have the following tensor components, and corresponding encoding quantity, position moment, and unknown parameter $m$, in that order from left to right:
$$
\begin{array}{ccccc}
	\tta_{11} & \leftrightarrow & q_x^2 & \expect{x^2/2} & m_0 \\
	\tta_{12} & \leftrightarrow & q_x\,q_y & \expect{x\,y} & m_1 \\
	\tta_{13} & \leftrightarrow & q_x\,q_z & \expect{x\,z} & m_2 \\
	\tta_{22} & \leftrightarrow & q_y^2 & \expect{y^2/2} & m_3 \\
	\tta_{23} & \leftrightarrow & q_y\,q_z & \expect{y\,z} & m_4 \\
	\tta_{33} & \leftrightarrow & q_z^2 & \expect{z^2/2} & m_5 \\
\end{array}
$$

For $\ttb$:
$$
\begin{array}{ccccc}
	\ttb_{11} & \leftrightarrow & q_x\,q'_x & \expect{x\,x'} & m_6 \\
	\ttb_{12} & \leftrightarrow & q_x\,q'_y & \expect{x\,y'} & m_7 \\
	\ttb_{13} & \leftrightarrow & q_x\,q'_z & \expect{x\,z'} & m_8 \\
	\ttb_{21} & \leftrightarrow & q_y\,q'_x & \expect{y\,x'} & m_9 \\
	\ttb_{22} & \leftrightarrow & q_y\,q'_y & \expect{y\,y'} & m_{10} \\
	\ttb_{23} & \leftrightarrow & q_y\,q'_z & \expect{y\,z'} & m_{11} \\
	\ttb_{31} & \leftrightarrow & q_z\,q'_x & \expect{z\,x'} & m_{12} \\
	\ttb_{32} & \leftrightarrow & q_z\,q'_y & \expect{z\,y'} & m_{13} \\
	\ttb_{33} & \leftrightarrow & q_z\,q'_z & \expect{z\,z'} & m_{14} \\
\end{array}
$$

For $\ttc$:
$$
\begin{array}{ccccc}
	\ttc_{11} & \leftrightarrow & {q'}_x^2 & \expect{x'^2/2} & m_{15} \\
	\ttc_{12} & \leftrightarrow & q'_x\,q'_y & \expect{x'\,y'} & m_{16} \\
	\ttc_{13} & \leftrightarrow & q'_x\,q'_z & \expect{x'\,z'} & m_{17} \\
	\ttc_{22} & \leftrightarrow & {q'}_y^2 & \expect{y'^2/2} & m_{18} \\
	\ttc_{23} & \leftrightarrow & q'_y\,q'_z & \expect{y'\,z'} & m_{19} \\
	\ttc_{33} & \leftrightarrow & {q'}_z^2 & \expect{z'^2/2} & m_{20} \\
\end{array}
$$

\subsection{Third order tensors $\ww$}
For $\wwa$:
$$
\begin{array}{cccc}
	\wwa_{111} & \leftrightarrow & q^3_x &  m_{21} \\
	\wwa_{112} & \leftrightarrow & q^2_x\,q_y & m_{22} \\
	\wwa_{113} & \leftrightarrow & q^2_x\,q_z & m_{23} \\
	\wwa_{122} & \leftrightarrow & q_x\,q^2_y & m_{24} \\
	\wwa_{123} & \leftrightarrow & q_x\,q_y\,q_z & m_{25} \\
	\wwa_{133} & \leftrightarrow & q_x\,q^2_z & m_{26} \\
	\wwa_{222} & \leftrightarrow & q^3_y & m_{27} \\
	\wwa_{223} & \leftrightarrow & q^2_y\,q_z & m_{28} \\
	\wwa_{233} & \leftrightarrow & q_y\,q^2_z & m_{29} \\
	\wwa_{333} & \leftrightarrow & q^3_z & m_{30} \\
\end{array}
$$

For $\wwb$:
$$
\begin{array}{cccc}
	\wwb_{111} & \leftrightarrow & q^2_x\,q'_x & m_{31} \\
	\wwb_{112} & \leftrightarrow & q^2_x\,q'_y & m_{32} \\
	\wwb_{113} & \leftrightarrow & q^2_x\,q'_z & m_{33} \\
	\wwb_{121} & \leftrightarrow & q_x\,q_y\,q'_x & m_{34} \\
	\wwb_{122} & \leftrightarrow & q_x\,q_y\,q'_y & m_{35} \\
	\wwb_{123} & \leftrightarrow & q_x\,q_y\,q'_z & m_{36} \\
	\wwb_{131} & \leftrightarrow & q_x\,q_z\,q'_x & m_{37} \\
	\wwb_{132} & \leftrightarrow & q_x\,q_z\,q'_y & m_{38} \\
	\wwb_{133} & \leftrightarrow & q_x\,q_z\,q'_z & m_{39} \\
	\wwb_{221} & \leftrightarrow & q^2_y\,q'_x & m_{40} \\
	\wwb_{222} & \leftrightarrow & q^2_y\,q'_y & m_{41} \\
	\wwb_{223} & \leftrightarrow & q^2_y\,q'_z & m_{42} \\
	\wwb_{231} & \leftrightarrow & q_y\,q_z\,q'_x & m_{43} \\
	\wwb_{232} & \leftrightarrow & q_y\,q_z\,q'_y & m_{44} \\
	\wwb_{233} & \leftrightarrow & q_y\,q_z\,q'_z & m_{45} \\
	\wwb_{331} & \leftrightarrow & q^2_z\,q'_x & m_{46} \\
	\wwb_{332} & \leftrightarrow & q^2_z\,q'_y & m_{47} \\
	\wwb_{333} & \leftrightarrow & q^2_z\,q'_z & m_{48} \\
\end{array}
$$

For $\wwc$:
$$
\begin{array}{ccccc}
	\wwc_{111} & \leftrightarrow & q'^2_x\,q_x & m_{49} \\
	\wwc_{112} & \leftrightarrow & q'_x\,q'_y\,q_x & m_{52} \\
	\wwc_{113} & \leftrightarrow & q'_x\,q'_z\,q_x & m_{55} \\
	\wwc_{122} & \leftrightarrow & q'^2_y\,q_x & m_{58} \\
	\wwc_{123} & \leftrightarrow & q'_y\,q'_z\,q_x & m_{61} \\
	\wwc_{133} & \leftrightarrow & q'^2_z\,q_x & m_{64} \\
	\wwc_{211} & \leftrightarrow & q'^2_x\,q_y & m_{50} \\
	\wwc_{212} & \leftrightarrow & q'_x\,q'_y\,q_y & m_{53} \\
	\wwc_{213} & \leftrightarrow & q'_x\,q'_z\,q_y & m_{56} \\
	\wwc_{222} & \leftrightarrow & q'^2_y\,q_y & m_{59} \\
	\wwc_{223} & \leftrightarrow & q'_y\,q'_z\,q_y & m_{62} \\
	\wwc_{233} & \leftrightarrow & q'^2_z\,q_y & m_{65} \\
	\wwc_{311} & \leftrightarrow & q'^2_x\,q_z & m_{51} \\
	\wwc_{312} & \leftrightarrow & q'_x\,q'_y\,q_z & m_{54} \\
	\wwc_{313} & \leftrightarrow & q'_x\,q'_z\,q_z & m_{57} \\
	\wwc_{322} & \leftrightarrow & q'^2_y\,q_z & m_{60} \\
	\wwc_{323} & \leftrightarrow & q'_y\,q'_z\,q_z & m_{63} \\
	\wwc_{333} & \leftrightarrow & q'^2_z\,q_z & m_{66} \\
\end{array}
$$

For $\wwd$:
$$
\begin{array}{cccc}
	\wwd_{111} & \leftrightarrow & q'^3_x & m_{67} \\
	\wwd_{112} & \leftrightarrow & q'^2_x\,q'_y & m_{68} \\
	\wwd_{113} & \leftrightarrow & q'^2_x\,q'_z & m_{69} \\
	\wwd_{122} & \leftrightarrow & q'_x\,q'^2_y & m_{70} \\
	\wwd_{123} & \leftrightarrow & q'_x\,q'_y\,q'_z & m_{71} \\
	\wwd_{133} & \leftrightarrow & q'_x\,q'^2_z & m_{72} \\
	\wwd_{222} & \leftrightarrow & q'^3_y & m_{73} \\
	\wwd_{223} & \leftrightarrow & q'^2_y\,q'_z & m_{74} \\
	\wwd_{233} & \leftrightarrow & q'_y\,q'^2_z & m_{75} \\
	\wwd_{333} & \leftrightarrow & q'^3_z & m_{76} \\
\end{array}
$$

\subsection{Fourth order tensors $\cc$}

For $\cca$:
$$
\begin{array}{cccc}
    \cca_{1111} & \leftrightarrow & q^4_x & m_{77} \\
    \cca_{1112} & \leftrightarrow & q^3_x\,q_y & m_{78} \\
    \cca_{1113} & \leftrightarrow & q^3_x\,q_z & m_{79} \\
    \cca_{1122} & \leftrightarrow & q^2_x\,q^2_y & m_{80} \\
    \cca_{1123} & \leftrightarrow & q^2_x\,q_y\,q_z & m_{81} \\
    \cca_{1133} & \leftrightarrow & q^2_x\,q^2_z & m_{82} \\
    \cca_{1222} & \leftrightarrow & q_x\,q^3_y & m_{83} \\
    \cca_{1223} & \leftrightarrow & q_x\,q^2_y\,q_z & m_{84} \\
    \cca_{1233} & \leftrightarrow & q_x\,q_y\,q^2_z & m_{85} \\
    \cca_{1333} & \leftrightarrow & q_x\,q^3_z & m_{86} \\
    \cca_{2222} & \leftrightarrow & q^4_y & m_{87} \\
    \cca_{2223} & \leftrightarrow & q^3_y\,q_z & m_{88} \\
    \cca_{2233} & \leftrightarrow & q^2_y\,q^2_z & m_{89} \\
    \cca_{2333} & \leftrightarrow & q_y\,q^3_z & m_{90} \\
    \cca_{3333} & \leftrightarrow & q^4_z & m_{91}
\end{array}
$$

For $\ccb$:
$$
\begin{array}{cccc}
    \ccb_{1111} & \leftrightarrow & q^3_x\,q'_x & m_{92} \\
    \ccb_{1112} & \leftrightarrow & q^3_x\,q'_y & m_{93} \\
    \ccb_{1113} & \leftrightarrow & q^3_x\,q'_z & m_{94} \\
    \ccb_{1121} & \leftrightarrow & q^2_x\,q_y\,q'_x & m_{95} \\
    \ccb_{1122} & \leftrightarrow & q^2_x\,q_y\,q'_y & m_{96} \\
    \ccb_{1123} & \leftrightarrow & q^2_x\,q_y\,q'_z & m_{97} \\
    \ccb_{1131} & \leftrightarrow & q^2_x\,q_z\,q'_x & m_{98} \\
    \ccb_{1132} & \leftrightarrow & q^2_x\,q_z\,q'_y & m_{99} \\
    \ccb_{1133} & \leftrightarrow & q^2_x\,q_z\,q'_z & m_{100} \\
    \ccb_{1221} & \leftrightarrow & q_x\,q^2_y\,q'_x & m_{101} \\
    \ccb_{1222} & \leftrightarrow & q_x\,q^2_y\,q'_y & m_{102} \\
    \ccb_{1223} & \leftrightarrow & q_x\,q^2_y\,q'_z & m_{103} \\
    \ccb_{1231} & \leftrightarrow & q_x\,q_y\,q_z\,q'_x & m_{104} \\
    \ccb_{1232} & \leftrightarrow & q_x\,q_y\,q_z\,q'_y & m_{105} \\
    \ccb_{1233} & \leftrightarrow & q_x\,q_y\,q_z\,q'_z & m_{106} \\
    \ccb_{1331} & \leftrightarrow & q_x\,q^2_z\,q'_x & m_{107} \\
    \ccb_{1332} & \leftrightarrow & q_x\,q^2_z\,q'_y & m_{108} \\
    \ccb_{1333} & \leftrightarrow & q_x\,q^2_z\,q'_z & m_{109} \\
    \ccb_{2221} & \leftrightarrow & q^3_y\,q'_x & m_{110} \\
    \ccb_{2222} & \leftrightarrow & q^3_y\,q'_y & m_{111} \\
    \ccb_{2223} & \leftrightarrow & q^3_y\,q'_z & m_{112} \\
    \ccb_{2231} & \leftrightarrow & q^2_y\,q_z\,q'_x & m_{113} \\
    \ccb_{2232} & \leftrightarrow & q^2_y\,q_z\,q'_y & m_{114} \\
    \ccb_{2233} & \leftrightarrow & q^2_y\,q_z\,q'_z & m_{115} \\
    \ccb_{2331} & \leftrightarrow & q_y\,q^2_z\,q'_x & m_{116} \\
    \ccb_{2332} & \leftrightarrow & q_y\,q^2_z\,q'_y & m_{117} \\
    \ccb_{2333} & \leftrightarrow & q_y\,q^2_z\,q'_z & m_{118} \\
    \ccb_{3331} & \leftrightarrow & q^3_z\,q'_x & m_{119} \\
    \ccb_{3332} & \leftrightarrow & q^3_z\,q'_y & m_{120} \\
    \ccb_{3333} & \leftrightarrow & q^3_z\,q'_z & m_{121}
\end{array}
$$

For $\ccc$:
$$
\begin{array}{cccc}
    \ccc_{1111} & \leftrightarrow & q^2_x\,q'^2_x & m_{122} \\
    \ccc_{1112} & \leftrightarrow & q^2_x\,q'_x\,q'_y & m_{123} \\
    \ccc_{1113} & \leftrightarrow & q^2_x\,q'_x\,q'_z & m_{124} \\
    \ccc_{1122} & \leftrightarrow & q^2_x\,q'^2_y & m_{125} \\
    \ccc_{1123} & \leftrightarrow & q^2_x\,q'_y\,q'_z & m_{126} \\
    \ccc_{1133} & \leftrightarrow & q^2_x\,q'^2_z & m_{127} \\
    \ccc_{1211} & \leftrightarrow & q_x\,q_y\,q'^2_x & m_{128} \\
    \ccc_{1212} & \leftrightarrow & q_x\,q_y\,q'_x\,q'_y & m_{129} \\
    \ccc_{1213} & \leftrightarrow & q_x\,q_y\,q'_x\,q'_z & m_{130} \\
    \ccc_{1222} & \leftrightarrow & q_x\,q_y\,q'^2_y & m_{131} \\
    \ccc_{1223} & \leftrightarrow & q_x\,q_y\,q'_y\,q'_z & m_{132} \\
    \ccc_{1233} & \leftrightarrow & q_x\,q_y\,q'^2_z & m_{133} \\
    \ccc_{1311} & \leftrightarrow & q_x\,q_z\,q'^2_x & m_{134} \\
    \ccc_{1312} & \leftrightarrow & q_x\,q_z\,q'_x\,q'_y & m_{135} \\
    \ccc_{1313} & \leftrightarrow & q_x\,q_z\,q'_x\,q'_z & m_{136} \\
    \ccc_{1322} & \leftrightarrow & q_x\,q_z\,q'^2_y & m_{137} \\
    \ccc_{1323} & \leftrightarrow & q_x\,q_z\,q'_y\,q'_z & m_{138} \\
    \ccc_{1333} & \leftrightarrow & q_x\,q_z\,q'^2_z & m_{139} \\
    \ccc_{2211} & \leftrightarrow & q^2_y\,q'^2_x & m_{140} \\
    \ccc_{2212} & \leftrightarrow & q^2_y\,q'_x\,q'_y & m_{141} \\
    \ccc_{2213} & \leftrightarrow & q^2_y\,q'_x\,q'_z & m_{142} \\
    \ccc_{2222} & \leftrightarrow & q^2_y\,q'^2_y & m_{143} \\
    \ccc_{2223} & \leftrightarrow & q^2_y\,q'_y\,q'_z & m_{144} \\
    \ccc_{2233} & \leftrightarrow & q^2_y\,q'^2_z & m_{145} \\
    \ccc_{2311} & \leftrightarrow & q_y\,q_z\,q'^2_x & m_{146} \\
    \ccc_{2312} & \leftrightarrow & q_y\,q_z\,q'_x\,q'_y & m_{147} \\
    \ccc_{2313} & \leftrightarrow & q_y\,q_z\,q'_x\,q'_z & m_{148} \\
    \ccc_{2322} & \leftrightarrow & q_y\,q_z\,q'^2_y & m_{149} \\
    \ccc_{2323} & \leftrightarrow & q_y\,q_z\,q'_y\,q'_z & m_{150} \\
    \ccc_{2333} & \leftrightarrow & q_y\,q_z\,q'^2_z & m_{151} \\
    \ccc_{3311} & \leftrightarrow & q^2_z\,q'^2_x & m_{152} \\
    \ccc_{3312} & \leftrightarrow & q^2_z\,q'_x\,q'_y & m_{153} \\
    \ccc_{3313} & \leftrightarrow & q^2_z\,q'_x\,q'_z & m_{154} \\
    \ccc_{3322} & \leftrightarrow & q^2_z\,q'^2_y & m_{155} \\
    \ccc_{3323} & \leftrightarrow & q^2_z\,q'_y\,q'_z & m_{156} \\
    \ccc_{3333} & \leftrightarrow & q^2_z\,q'^2_z & m_{157}
\end{array}
$$

For $\ccd$:
$$
\begin{array}{cccc}
    \ccd_{1111} & \leftrightarrow & q'^3_x\,q_x & m_{158} \\
    \ccd_{1112} & \leftrightarrow & q'^2_x\,q'_y\,q_x & m_{161} \\
    \ccd_{1113} & \leftrightarrow & q'^2_x\,q'_z\,q_x & m_{164} \\
    \ccd_{1122} & \leftrightarrow & q'_x\,q'^2_y\,q_x & m_{167} \\
    \ccd_{1123} & \leftrightarrow & q'_x\,q'_y\,q'_z\,q_x & m_{170} \\
    \ccd_{1133} & \leftrightarrow & q'_x\,q'^2_z\,q_x & m_{173} \\
    \ccd_{1222} & \leftrightarrow & q'^3_y\,q_x & m_{176} \\
    \ccd_{1223} & \leftrightarrow & q'^2_y\,q'_z\,q_x & m_{179} \\
    \ccd_{1233} & \leftrightarrow & q'_y\,q'^2_z\,q_x & m_{182} \\
    \ccd_{1333} & \leftrightarrow & q'^3_z\,q_x & m_{185} \\
    \ccd_{2111} & \leftrightarrow & q'^3_x\,q_y & m_{159} \\
    \ccd_{2112} & \leftrightarrow & q'^2_x\,q'_y\,q_y & m_{162} \\
    \ccd_{2113} & \leftrightarrow & q'^2_x\,q'_z\,q_y & m_{165} \\
    \ccd_{2122} & \leftrightarrow & q'_x\,q'^2_y\,q_y & m_{168} \\
    \ccd_{2123} & \leftrightarrow & q'_x\,q'_y\,q'_z\,q_y & m_{171} \\
    \ccd_{2133} & \leftrightarrow & q'_x\,q'^2_z\,q_y & m_{174} \\
    \ccd_{2222} & \leftrightarrow & q'^3_y\,q_y & m_{177} \\
    \ccd_{2223} & \leftrightarrow & q'^2_y\,q'_z\,q_y & m_{180} \\
    \ccd_{2233} & \leftrightarrow & q'_y\,q'^2_z\,q_y & m_{183} \\
    \ccd_{2333} & \leftrightarrow & q'^3_z\,q_y & m_{186} \\
    \ccd_{3111} & \leftrightarrow & q'^3_x\,q_z & m_{160} \\
    \ccd_{3112} & \leftrightarrow & q'^2_x\,q'_y\,q_z & m_{163} \\
    \ccd_{3113} & \leftrightarrow & q'^2_x\,q'_z\,q_z & m_{166} \\
    \ccd_{3122} & \leftrightarrow & q'_x\,q'^2_y\,q_z & m_{169} \\
    \ccd_{3123} & \leftrightarrow & q'_x\,q'_y\,q'_z\,q_z & m_{172} \\
    \ccd_{3133} & \leftrightarrow & q'_x\,q'^2_z\,q_z & m_{175} \\
    \ccd_{3222} & \leftrightarrow & q'^3_y\,q_z & m_{178} \\
    \ccd_{3223} & \leftrightarrow & q'^2_y\,q'_z\,q_z & m_{181} \\
    \ccd_{3233} & \leftrightarrow & q'_y\,q'^2_z\,q_z & m_{184} \\
    \ccd_{3333} & \leftrightarrow & q'^3_z\,q_z & m_{187}
\end{array}
$$

For $\cce$:
$$
\begin{array}{cccc}
    \cce_{1111} & \leftrightarrow & q'^4_x & m_{188} \\
    \cce_{1112} & \leftrightarrow & q'^3_x\,q'_y & m_{189} \\
    \cce_{1113} & \leftrightarrow & q'^3_x\,q'_z & m_{190} \\
    \cce_{1122} & \leftrightarrow & q'^2_x\,q'^2_y & m_{191} \\
    \cce_{1123} & \leftrightarrow & q'^2_x\,q'_y\,q'_z & m_{192} \\
    \cce_{1133} & \leftrightarrow & q'^2_x\,q'^2_z & m_{193} \\
    \cce_{1222} & \leftrightarrow & q'_x\,q'^3_y & m_{194} \\
    \cce_{1223} & \leftrightarrow & q'_x\,q'^2_y\,q'_z & m_{195} \\
    \cce_{1233} & \leftrightarrow & q'_x\,q'_y\,q'^2_z & m_{196} \\
    \cce_{1333} & \leftrightarrow & q'_x\,q'^3_z & m_{197} \\
    \cce_{2222} & \leftrightarrow & q'^4_y & m_{198} \\
    \cce_{2223} & \leftrightarrow & q'^3_y\,q'_z & m_{199} \\
    \cce_{2233} & \leftrightarrow & q'^2_y\,q'^2_z & m_{200} \\
    \cce_{2333} & \leftrightarrow & q'_y\,q'^3_z & m_{201} \\
    \cce_{3333} & \leftrightarrow & q'^4_z & m_{202}
\end{array}
$$

\section{$\hat{\bf{v}}$-invariants} \label{app:pinv}
\renewcommand{\theequation}{\arabic{equation}d}
\setcounter{equation}{0}
Given a set of tensors $\{A_{ij}, \ldots, B_{ijkl}, \delta_{ij}\}$, where we have also explicitly listed $\delta_{ij}$, the metric tensor in cartesian coordinates (allowing the trace operation), invariants are typically formed by tensor products and taking traces. However, if we extend the set to 
$\{A_{ij}, \ldots, B_{ijkl}, \delta_{ij}, v_i\}$ where $\hat{\bf{v}}= v_i$ is a chosen unit vector,
more invariants can be formed. In particular, using $\hat{\bf{v}}$, which we view as a preferred direction, we can project tensors onto the $v$-axis containing $\hat{\bf{v}}$ or onto the plane orthogonal to $\hat{\bf{v}}$. From these projected tensors, we may then form regular invariants. 
The projection operators are simply 
$$
f_{ij}=v_iv_j \mbox{ and } h_{ij}=\delta_{ij}-v_i v_j.
$$
Note that $h_{ij}v_i=0$, that $h_{ik}h_{kl}=h_{il}$ and that the definitions are independent of
$\hat{\bf{v}} \to -\hat{\bf{v}}$. For example,
\begin{equation}
    u_i \mapsto w_i=u_j f_{ji} \notag
\end{equation}
clearly projects $u_i$ onto the $v$-axis, and
\begin{equation}
    u_i \mapsto w_i=u_jh_{ij} \notag
\end{equation}
gives a vector orthogonal to $v_i$.
For a second order tensor $\text{T}_{ij}$, the projection onto the $v$-axis is
\begin{equation}
    \text{T}_{ij} \to \text{S}_{ij}=\text{T}_{kl}f_{ki}f_{lj}, \notag
\end{equation}
and the trace of $S_{ij}$ simply gives $\text{T}_{ij}v_iv_j$, which is the component of the tensor along the $v$-axis.
The orthogonal projection is
\begin{equation}
    \text{T}_{ij} \to \text{P}_{ij}=\text{T}_{kl}h_{ik}h_{jl}, \notag
\end{equation}
and the trace $\text{P}_{ii}=\text{P}_{ij}\delta_{ij}$ is then readily found to be 
$\text{P}_{ij}\delta_{ij}=\text{T}_{ij}h_{ij}=\text{T}_{ij}(\delta_{ij}-v_i v_j)$.
However, to facilitate the comparison between different  $\hat{\bf{v}}$-invariants, we adopt the convention that traces in the plane orthogonal are taken using the trace operator $\frac{1}{2}h_{ij}$.

Taking the preferred direction $\hat{\bf{v}}$ to be
$\hat{\bf{y}}=(0,1,0)^\top$, these measures for  $\ttm_{ij}$ then give the $\hat{\bf{y}}$-invariants
\begin{align}
    &\ttm_{22} \\
    &\left(\ttm_{11}+\ttm_{33}\right)/2,
\end{align}
for $ m=1,2,3$. (Due to the factor $1/2$, these scalars are equal if $\bttm$ is isotropic.)
For the fourth order tensors, the approach is similar. The orthogonal projection becomes
\begin{equation}
    \cc_{ijkl} \mapsto \text{K}^{(m)}_{ijkl} = \cc_{pqrs}h_{ip}h_{jq}h_{kr}h_{ls}, \notag
\end{equation}
and it is also possible to mix $f_{ij}$ and $h_{ij}$ to form, e.g., $\cc_{pqrs}f_{pi}f_{qj}h_{rk}h_{sl}$.

The $\hat{\bf{v}}$-invariants for $\cc_{ijkl}$ differ slightly depending on the symmetries of the tensors $\cc_{ijkl}$ themselves. With $\cc_{ijkl}$ being $\cca_{ijkl}$ or $\cce_{ijkl}$, which have full symmetry, we are led to the scalars (taking $\hat{\bf{v}}=\hat{\bf{y}}$) which are also valid for $m=2,3,4$ 
\begin{align}
    \Gamma^{(m)}_1=\ &\cc_{2222} \\
    \Gamma^{(m)}_2=\ &\left(\cc_{2211}+\cc_{2233}\right)/2 \\
    \Gamma^{(m)}_3=\ &\left(\cc_{1111}+\cc_{1133}+\cc_{3311}+\cc_{3333}\right)/4.    
\end{align}
With $\cc_{ijkl}$ being one of $\ccb_{ijkl}$, $\ccc_{ijkl}$ or $\ccd_{ijkl}$, which all have less symmetry, we get additional $\hat{\bf{y}}$-invariants. For $\ccb_{ijkl}$, $\ccc_{ijkl}$ and $\ccd_{ijkl}$, 
we get 
\begin{equation}
    \left(\cc_{1122}+\cc_{3322}\right)/2, \quad m=2,3,4
\end{equation}
and for $\ccc_{ijkl}$ we also get
\begin{align}
    &\left(\ccc_{2121}+\ccc_{2323}\right)/2 \\
    &\left(\ccc_{1111}+\ccc_{1313}+\ccc_{3131}+\ccc_{3333}\right)/4.
\end{align}
Again, we stress that these are just a few of the invariants available, and that these quantities are obtained for $\hat{\bf{v}}=\hat{\bf{y}}$.

\section*{CRediT authorship contribution statement}
\textbf{Alfredo Ordinola:} Conceptualization, data curation, formal analysis, investigation, methodology, software, visualization, writing - original draft. 
\textbf{Magnus Herberthson:} Conceptualization, investigation, methodology, supervision, writing - original draft. 
\textbf{Evren Özarslan:} Conceptualization, investigation, methodology, resources, supervision, writing - original draft.

\section*{Acknowledgments}
This work was supported by funds from the Swedish Research Council (Dnr 2022-04715 and Dnr 2023-04933).
The authors thank Walker S. Jackson for providing the samples and Anders Eklund for his support acquiring the benchtop MRI system.

\clearpage


\begin{thebibliography}{32}%
	\makeatletter
	\providecommand \@ifxundefined [1]{%
		\@ifx{#1\undefined}
	}%
	\providecommand \@ifnum [1]{%
		\ifnum #1\expandafter \@firstoftwo
		\else \expandafter \@secondoftwo
		\fi
	}%
	\providecommand \@ifx [1]{%
		\ifx #1\expandafter \@firstoftwo
		\else \expandafter \@secondoftwo
		\fi
	}%
	\providecommand \natexlab [1]{#1}%
	\providecommand \enquote  [1]{``#1''}%
	\providecommand \bibnamefont  [1]{#1}%
	\providecommand \bibfnamefont [1]{#1}%
	\providecommand \citenamefont [1]{#1}%
	\providecommand \href@noop [0]{\@secondoftwo}%
	\providecommand \href [0]{\begingroup \@sanitize@url \@href}%
	\providecommand \@href[1]{\@@startlink{#1}\@@href}%
	\providecommand \@@href[1]{\endgroup#1\@@endlink}%
	\providecommand \@sanitize@url [0]{\catcode `\\12\catcode `\$12\catcode
		`\&12\catcode `\#12\catcode `\^12\catcode `\_12\catcode `\%12\relax}%
	\providecommand \@@startlink[1]{}%
	\providecommand \@@endlink[0]{}%
	\providecommand \url  [0]{\begingroup\@sanitize@url \@url }%
	\providecommand \@url [1]{\endgroup\@href {#1}{\urlprefix }}%
	\providecommand \urlprefix  [0]{URL }%
	\providecommand \Eprint [0]{\href }%
	\providecommand \doibase [0]{http://dx.doi.org/}%
	\providecommand \selectlanguage [0]{\@gobble}%
	\providecommand \bibinfo  [0]{\@secondoftwo}%
	\providecommand \bibfield  [0]{\@secondoftwo}%
	\providecommand \translation [1]{[#1]}%
	\providecommand \BibitemOpen [0]{}%
	\providecommand \bibitemStop [0]{}%
	\providecommand \bibitemNoStop [0]{.\EOS\space}%
	\providecommand \EOS [0]{\spacefactor3000\relax}%
	\providecommand \BibitemShut  [1]{\csname bibitem#1\endcsname}%
	\let\auto@bib@innerbib\@empty
	\bibitem [{\citenamefont {Grebenkov}(2007)}]{Grebenkov07}%
	\BibitemOpen
	\bibfield  {author} {\bibinfo {author} {\bibfnamefont {D.~S.}\ \bibnamefont
			{Grebenkov}},\ }\href {\doibase 10.1103/RevModPhys.79.1077} {\bibfield
		{journal} {\bibinfo  {journal} {Reviews of Modern Physics}\ }\textbf
		{\bibinfo {volume} {79}},\ \bibinfo {pages} {1077} (\bibinfo {year}
		{2007})}\BibitemShut {NoStop}%
	\bibitem [{\citenamefont {Stejskal}\ and\ \citenamefont
		{Tanner}(1965)}]{StejskalTanner65}%
	\BibitemOpen
	\bibfield  {author} {\bibinfo {author} {\bibfnamefont {E.~O.}\ \bibnamefont
			{Stejskal}}\ and\ \bibinfo {author} {\bibfnamefont {J.~E.}\ \bibnamefont
			{Tanner}},\ }\href {\doibase 10.1063/1.1695690} {\bibfield  {journal}
		{\bibinfo  {journal} {Journal of Chemical Physics}\ }\textbf {\bibinfo
			{volume} {42}},\ \bibinfo {pages} {288} (\bibinfo {year} {1965})}\BibitemShut
	{NoStop}%
	\bibitem [{\citenamefont {Cory}\ and\ \citenamefont {Garroway}(1990)}]{Cory90}%
	\BibitemOpen
	\bibfield  {author} {\bibinfo {author} {\bibfnamefont {D.~G.}\ \bibnamefont
			{Cory}}\ and\ \bibinfo {author} {\bibfnamefont {A.~N.}\ \bibnamefont
			{Garroway}},\ }\href {\doibase 10.1002/mrm.1910140303} {\bibfield  {journal}
		{\bibinfo  {journal} {Magnetic Resonance in Medicine}\ }\textbf {\bibinfo
			{volume} {14}},\ \bibinfo {pages} {435} (\bibinfo {year} {1990})}\BibitemShut
	{NoStop}%
	\bibitem [{\citenamefont {Telkki}\ and\ \citenamefont
		{Jokisaari}(2009)}]{Telkki09}%
	\BibitemOpen
	\bibfield  {author} {\bibinfo {author} {\bibfnamefont {V.-V.}\ \bibnamefont
			{Telkki}}\ and\ \bibinfo {author} {\bibfnamefont {J.}~\bibnamefont
			{Jokisaari}},\ }\href {\doibase 10.1039/B817727A} {\bibfield  {journal}
		{\bibinfo  {journal} {Physical Chemistry Chemical Physics}\ }\textbf
		{\bibinfo {volume} {11}},\ \bibinfo {pages} {1167} (\bibinfo {year}
		{2009})}\BibitemShut {NoStop}%
	\bibitem [{\citenamefont {Han}\ \emph {et~al.}(2000)\citenamefont {Han},
		\citenamefont {Stapf},\ and\ \citenamefont {Blümich}}]{Han00}%
	\BibitemOpen
	\bibfield  {author} {\bibinfo {author} {\bibfnamefont {S.-I.}\ \bibnamefont
			{Han}}, \bibinfo {author} {\bibfnamefont {S.}~\bibnamefont {Stapf}}, \ and\
		\bibinfo {author} {\bibfnamefont {B.}~\bibnamefont {Blümich}},\ }\href
	{\doibase 10.1006/jmre.2000.2145} {\bibfield  {journal} {\bibinfo  {journal}
			{Journal of Magnetic Resonance}\ }\textbf {\bibinfo {volume} {146}},\
		\bibinfo {pages} {169} (\bibinfo {year} {2000})}\BibitemShut {NoStop}%
	\bibitem [{\citenamefont {Laun}\ \emph {et~al.}(2011)\citenamefont {Laun},
		\citenamefont {Kuder}, \citenamefont {Semmler},\ and\ \citenamefont
		{Stieltjes}}]{Laun11}%
	\BibitemOpen
	\bibfield  {author} {\bibinfo {author} {\bibfnamefont {F.~B.}\ \bibnamefont
			{Laun}}, \bibinfo {author} {\bibfnamefont {T.~A.}\ \bibnamefont {Kuder}},
		\bibinfo {author} {\bibfnamefont {W.}~\bibnamefont {Semmler}}, \ and\
		\bibinfo {author} {\bibfnamefont {B.}~\bibnamefont {Stieltjes}},\ }\href
	{\doibase 10.1103/PhysRevLett.107.048102} {\bibfield  {journal} {\bibinfo
			{journal} {Physical Review Letters}\ }\textbf {\bibinfo {volume} {107}},\
		\bibinfo {pages} {048102} (\bibinfo {year} {2011})}\BibitemShut {NoStop}%
	\bibitem [{\citenamefont {\"Ozarslan}\ \emph {et~al.}(2023)\citenamefont
		{\"Ozarslan}, \citenamefont {Yolcu}, \citenamefont {Ordinola}, \citenamefont
		{Boito}, \citenamefont {Dela~Haije}, \citenamefont {Højgaard~Jensen},\ and\
		\citenamefont {Herberthson}}]{Ozarslan23}%
	\BibitemOpen
	\bibfield  {author} {\bibinfo {author} {\bibfnamefont {E.}~\bibnamefont
			{\"Ozarslan}}, \bibinfo {author} {\bibfnamefont {C.}~\bibnamefont {Yolcu}},
		\bibinfo {author} {\bibfnamefont {A.}~\bibnamefont {Ordinola}}, \bibinfo
		{author} {\bibfnamefont {D.}~\bibnamefont {Boito}}, \bibinfo {author}
		{\bibfnamefont {T.}~\bibnamefont {Dela~Haije}}, \bibinfo {author}
		{\bibfnamefont {M.}~\bibnamefont {Højgaard~Jensen}}, \ and\ \bibinfo
		{author} {\bibfnamefont {M.}~\bibnamefont {Herberthson}},\ }\href {\doibase
		10.1063/5.0146304} {\bibfield  {journal} {\bibinfo  {journal} {The Journal of
				Chemical Physics}\ }\textbf {\bibinfo {volume} {158}},\ \bibinfo {pages}
		{161102} (\bibinfo {year} {2023})}\BibitemShut {NoStop}%
	\bibitem [{\citenamefont {Ordinola}\ \emph {et~al.}(2022)\citenamefont
		{Ordinola}, \citenamefont {Jackson},\ and\ \citenamefont
		{Özarslan}}]{Ordinola22ISMRM}%
	\BibitemOpen
	\bibfield  {author} {\bibinfo {author} {\bibfnamefont {A.}~\bibnamefont
			{Ordinola}}, \bibinfo {author} {\bibfnamefont {W.~S.}\ \bibnamefont
			{Jackson}}, \ and\ \bibinfo {author} {\bibfnamefont {E.}~\bibnamefont
			{Özarslan}},\ }in\ \href@noop {} {\emph {\bibinfo {booktitle} {2022
				ISMRM-ISMRT Annual Meeting and Exhibition}}}\ (\bibinfo {organization}
	{ISMRM},\ \bibinfo {address} {London, UK},\ \bibinfo {year} {2022})\ \bibinfo
	{note} {program Number: 1630}\BibitemShut {NoStop}%
	\bibitem [{\citenamefont {Ordinola}\ \emph {et~al.}(2025)\citenamefont
		{Ordinola}, \citenamefont {Herberthson},\ and\ \citenamefont
		{Özarslan}}]{Ordinola25ISMRM}%
	\BibitemOpen
	\bibfield  {author} {\bibinfo {author} {\bibfnamefont {A.}~\bibnamefont
			{Ordinola}}, \bibinfo {author} {\bibfnamefont {M.}~\bibnamefont
			{Herberthson}}, \ and\ \bibinfo {author} {\bibfnamefont {E.}~\bibnamefont
			{Özarslan}},\ }in\ \href@noop {} {\emph {\bibinfo {booktitle} {2025
				ISMRM-ISMRT Annual Meeting and Exhibition}}},\ Vol.~\bibinfo {volume} {32}\
	(\bibinfo {organization} {ISMRM},\ \bibinfo {address} {Honolulu, Hawai'i,
		USA},\ \bibinfo {year} {2025})\ \bibinfo {note} {program Number:
		0715}\BibitemShut {NoStop}%
	\bibitem [{\citenamefont {Ordinola}\ \emph {et~al.}(2026)\citenamefont
		{Ordinola}, \citenamefont {Herberthson}, \citenamefont {Jackson},\ and\
		\citenamefont {Özarslan}}]{Ordinola26}%
	\BibitemOpen
	\bibfield  {author} {\bibinfo {author} {\bibfnamefont {A.}~\bibnamefont
			{Ordinola}}, \bibinfo {author} {\bibfnamefont {M.}~\bibnamefont
			{Herberthson}}, \bibinfo {author} {\bibfnamefont {W.~S.}\ \bibnamefont
			{Jackson}}, \ and\ \bibinfo {author} {\bibfnamefont {E.}~\bibnamefont
			{Özarslan}},\ }\href {\doibase 10.1093/pnasnexus/pgag293} {\bibfield
		{journal} {\bibinfo  {journal} {PNAS Nexus}\ }\textbf {\bibinfo {volume}
			{5}},\ \bibinfo {pages} {pgag293} (\bibinfo {year} {2026})}\BibitemShut
	{NoStop}%
	\bibitem [{\citenamefont {Ordinola}\ and\ \citenamefont
		{Özarslan}(2022)}]{Ordinola22ISMRMb}%
	\BibitemOpen
	\bibfield  {author} {\bibinfo {author} {\bibfnamefont {A.}~\bibnamefont
			{Ordinola}}\ and\ \bibinfo {author} {\bibfnamefont {E.}~\bibnamefont
			{Özarslan}},\ }in\ \href@noop {} {\emph {\bibinfo {booktitle} {2022
				ISMRM-ISMRT Annual Meeting and Exhibition}}}\ (\bibinfo {organization}
	{ISMRM},\ \bibinfo {address} {London, UK},\ \bibinfo {year} {2022})\ \bibinfo
	{note} {program Number: 875}\BibitemShut {NoStop}%
	\bibitem [{\citenamefont {Basser}\ \emph {et~al.}(1994)\citenamefont {Basser},
		\citenamefont {Mattiello},\ and\ \citenamefont {LeBihan}}]{Basser94}%
	\BibitemOpen
	\bibfield  {author} {\bibinfo {author} {\bibfnamefont {P.}~\bibnamefont
			{Basser}}, \bibinfo {author} {\bibfnamefont {J.}~\bibnamefont {Mattiello}}, \
		and\ \bibinfo {author} {\bibfnamefont {D.}~\bibnamefont {LeBihan}},\ }\href
	{\doibase 10.1016/S0006-3495(94)80775-1} {\bibfield  {journal} {\bibinfo
			{journal} {Biophysical Journal}\ }\textbf {\bibinfo {volume} {66}},\ \bibinfo
		{pages} {259} (\bibinfo {year} {1994})}\BibitemShut {NoStop}%
	\bibitem [{\citenamefont {Basser}\ and\ \citenamefont
		{Pierpaoli}(1996)}]{Basser96}%
	\BibitemOpen
	\bibfield  {author} {\bibinfo {author} {\bibfnamefont {P.~J.}\ \bibnamefont
			{Basser}}\ and\ \bibinfo {author} {\bibfnamefont {C.}~\bibnamefont
			{Pierpaoli}},\ }\href {\doibase 10.1006/jmrb.1996.0086} {\bibfield  {journal}
		{\bibinfo  {journal} {Journal of Magnetic Resonance, Series B}\ }\textbf
		{\bibinfo {volume} {111}},\ \bibinfo {pages} {209} (\bibinfo {year}
		{1996})}\BibitemShut {NoStop}%
	\bibitem [{\citenamefont {Jensen}\ \emph {et~al.}(2005)\citenamefont {Jensen},
		\citenamefont {Helpern}, \citenamefont {Ramani}, \citenamefont {Lu},\ and\
		\citenamefont {Kaczynski}}]{Jensen05}%
	\BibitemOpen
	\bibfield  {author} {\bibinfo {author} {\bibfnamefont {J.~H.}\ \bibnamefont
			{Jensen}}, \bibinfo {author} {\bibfnamefont {J.~A.}\ \bibnamefont {Helpern}},
		\bibinfo {author} {\bibfnamefont {A.}~\bibnamefont {Ramani}}, \bibinfo
		{author} {\bibfnamefont {H.}~\bibnamefont {Lu}}, \ and\ \bibinfo {author}
		{\bibfnamefont {K.}~\bibnamefont {Kaczynski}},\ }\href {\doibase
		10.1002/mrm.20508} {\bibfield  {journal} {\bibinfo  {journal} {Magnetic
				Resonance in Medicine}\ }\textbf {\bibinfo {volume} {53}},\ \bibinfo {pages}
		{1432} (\bibinfo {year} {2005})}\BibitemShut {NoStop}%
	\bibitem [{\citenamefont {Westin}\ \emph {et~al.}(2016)\citenamefont {Westin},
		\citenamefont {Knutsson}, \citenamefont {Pasternak}, \citenamefont
		{Szczepankiewicz}, \citenamefont {Özarslan}, \citenamefont {{van Westen}},
		\citenamefont {Mattisson}, \citenamefont {Bogren}, \citenamefont {O'Donnell},
		\citenamefont {Kubicki}, \citenamefont {Topgaard},\ and\ \citenamefont
		{Nilsson}}]{Westin16}%
	\BibitemOpen
	\bibfield  {author} {\bibinfo {author} {\bibfnamefont {C.-F.}\ \bibnamefont
			{Westin}}, \bibinfo {author} {\bibfnamefont {H.}~\bibnamefont {Knutsson}},
		\bibinfo {author} {\bibfnamefont {O.}~\bibnamefont {Pasternak}}, \bibinfo
		{author} {\bibfnamefont {F.}~\bibnamefont {Szczepankiewicz}}, \bibinfo
		{author} {\bibfnamefont {E.}~\bibnamefont {Özarslan}}, \bibinfo {author}
		{\bibfnamefont {D.}~\bibnamefont {{van Westen}}}, \bibinfo {author}
		{\bibfnamefont {C.}~\bibnamefont {Mattisson}}, \bibinfo {author}
		{\bibfnamefont {M.}~\bibnamefont {Bogren}}, \bibinfo {author} {\bibfnamefont
			{L.~J.}\ \bibnamefont {O'Donnell}}, \bibinfo {author} {\bibfnamefont
			{M.}~\bibnamefont {Kubicki}}, \bibinfo {author} {\bibfnamefont
			{D.}~\bibnamefont {Topgaard}}, \ and\ \bibinfo {author} {\bibfnamefont
			{M.}~\bibnamefont {Nilsson}},\ }\href {\doibase
		10.1016/j.neuroimage.2016.02.039} {\bibfield  {journal} {\bibinfo  {journal}
			{NeuroImage}\ }\textbf {\bibinfo {volume} {135}},\ \bibinfo {pages} {345}
		(\bibinfo {year} {2016})}\BibitemShut {NoStop}%
	\bibitem [{\citenamefont {Henriques}\ \emph {et~al.}(2020)\citenamefont
		{Henriques}, \citenamefont {Jespersen},\ and\ \citenamefont
		{Shemesh}}]{Henriques20}%
	\BibitemOpen
	\bibfield  {author} {\bibinfo {author} {\bibfnamefont {R.~N.}\ \bibnamefont
			{Henriques}}, \bibinfo {author} {\bibfnamefont {S.~N.}\ \bibnamefont
			{Jespersen}}, \ and\ \bibinfo {author} {\bibfnamefont {N.}~\bibnamefont
			{Shemesh}},\ }\href {\doibase 10.1016/j.neuroimage.2020.116605} {\bibfield
		{journal} {\bibinfo  {journal} {NeuroImage}\ }\textbf {\bibinfo {volume}
			{211}},\ \bibinfo {pages} {116605} (\bibinfo {year} {2020})}\BibitemShut
	{NoStop}%
	\bibitem [{\citenamefont {Paulsen}\ \emph {et~al.}(2015)\citenamefont
		{Paulsen}, \citenamefont {{\"O}zarslan}, \citenamefont {Komlosh},
		\citenamefont {Basser},\ and\ \citenamefont {Song}}]{Paulsen15}%
	\BibitemOpen
	\bibfield  {author} {\bibinfo {author} {\bibfnamefont {J.~L.}\ \bibnamefont
			{Paulsen}}, \bibinfo {author} {\bibfnamefont {E.}~\bibnamefont
			{{\"O}zarslan}}, \bibinfo {author} {\bibfnamefont {M.~E.}\ \bibnamefont
			{Komlosh}}, \bibinfo {author} {\bibfnamefont {P.~J.}\ \bibnamefont {Basser}},
		\ and\ \bibinfo {author} {\bibfnamefont {Y.-Q.}\ \bibnamefont {Song}},\
	}\href {\doibase 10.1002/nbm.3363} {\bibfield  {journal} {\bibinfo  {journal}
			{NMR Biomed}\ }\textbf {\bibinfo {volume} {28}},\ \bibinfo {pages} {1550}
		(\bibinfo {year} {2015})}\BibitemShut {NoStop}%
	\bibitem [{\citenamefont {Özarslan}\ \emph {et~al.}(2005)\citenamefont
		{Özarslan}, \citenamefont {Vemuri},\ and\ \citenamefont
		{Mareci}}]{Ozarslan05}%
	\BibitemOpen
	\bibfield  {author} {\bibinfo {author} {\bibfnamefont {E.}~\bibnamefont
			{Özarslan}}, \bibinfo {author} {\bibfnamefont {B.~C.}\ \bibnamefont
			{Vemuri}}, \ and\ \bibinfo {author} {\bibfnamefont {T.~H.}\ \bibnamefont
			{Mareci}},\ }\href {\doibase 10.1002/mrm.20411} {\bibfield  {journal}
		{\bibinfo  {journal} {Magnetic Resonance in Medicine}\ }\textbf {\bibinfo
			{volume} {53}},\ \bibinfo {pages} {866} (\bibinfo {year} {2005})}\BibitemShut
	{NoStop}%
	\bibitem [{\citenamefont {Tabesh}\ \emph {et~al.}(2011)\citenamefont {Tabesh},
		\citenamefont {Jensen}, \citenamefont {Ardekani},\ and\ \citenamefont
		{Helpern}}]{Tabesh11}%
	\BibitemOpen
	\bibfield  {author} {\bibinfo {author} {\bibfnamefont {A.}~\bibnamefont
			{Tabesh}}, \bibinfo {author} {\bibfnamefont {J.~H.}\ \bibnamefont {Jensen}},
		\bibinfo {author} {\bibfnamefont {B.~A.}\ \bibnamefont {Ardekani}}, \ and\
		\bibinfo {author} {\bibfnamefont {J.~A.}\ \bibnamefont {Helpern}},\ }\href
	{\doibase 10.1002/mrm.22655} {\bibfield  {journal} {\bibinfo  {journal}
			{Magnetic Resonance in Medicine}\ }\textbf {\bibinfo {volume} {65}},\
		\bibinfo {pages} {823} (\bibinfo {year} {2011})}\BibitemShut {NoStop}%
	\bibitem [{\citenamefont {Song}\ \emph {et~al.}(2002)\citenamefont {Song},
		\citenamefont {Sun}, \citenamefont {Ramsbottom}, \citenamefont {Chang},
		\citenamefont {Russell},\ and\ \citenamefont {Cross}}]{Song02}%
	\BibitemOpen
	\bibfield  {author} {\bibinfo {author} {\bibfnamefont {S.-K.}\ \bibnamefont
			{Song}}, \bibinfo {author} {\bibfnamefont {S.-W.}\ \bibnamefont {Sun}},
		\bibinfo {author} {\bibfnamefont {M.~J.}\ \bibnamefont {Ramsbottom}},
		\bibinfo {author} {\bibfnamefont {C.}~\bibnamefont {Chang}}, \bibinfo
		{author} {\bibfnamefont {J.}~\bibnamefont {Russell}}, \ and\ \bibinfo
		{author} {\bibfnamefont {A.~H.}\ \bibnamefont {Cross}},\ }\href {\doibase
		10.1006/nimg.2002.1267} {\bibfield  {journal} {\bibinfo  {journal}
			{NeuroImage}\ }\textbf {\bibinfo {volume} {17}},\ \bibinfo {pages} {1429}
		(\bibinfo {year} {2002})}\BibitemShut {NoStop}%
	\bibitem [{\citenamefont {Koay}\ \emph {et~al.}(2006)\citenamefont {Koay},
		\citenamefont {Chang}, \citenamefont {Carew}, \citenamefont {Pierpaoli},\
		and\ \citenamefont {Basser}}]{Koay06}%
	\BibitemOpen
	\bibfield  {author} {\bibinfo {author} {\bibfnamefont {C.~G.}\ \bibnamefont
			{Koay}}, \bibinfo {author} {\bibfnamefont {L.-C.}\ \bibnamefont {Chang}},
		\bibinfo {author} {\bibfnamefont {J.~D.}\ \bibnamefont {Carew}}, \bibinfo
		{author} {\bibfnamefont {C.}~\bibnamefont {Pierpaoli}}, \ and\ \bibinfo
		{author} {\bibfnamefont {P.~J.}\ \bibnamefont {Basser}},\ }\href {\doibase
		10.1016/j.jmr.2006.06.020} {\bibfield  {journal} {\bibinfo  {journal}
			{Journal of Magnetic Resonance}\ }\textbf {\bibinfo {volume} {182}},\
		\bibinfo {pages} {115} (\bibinfo {year} {2006})}\BibitemShut {NoStop}%
	\bibitem [{\citenamefont {Bernstein}\ \emph {et~al.}(1998)\citenamefont
		{Bernstein}, \citenamefont {Zhou}, \citenamefont {Polzin}, \citenamefont
		{King}, \citenamefont {Ganin}, \citenamefont {Pelc},\ and\ \citenamefont
		{Glover}}]{Bernstein98}%
	\BibitemOpen
	\bibfield  {author} {\bibinfo {author} {\bibfnamefont {M.~A.}\ \bibnamefont
			{Bernstein}}, \bibinfo {author} {\bibfnamefont {X.~J.}\ \bibnamefont {Zhou}},
		\bibinfo {author} {\bibfnamefont {J.~A.}\ \bibnamefont {Polzin}}, \bibinfo
		{author} {\bibfnamefont {K.~F.}\ \bibnamefont {King}}, \bibinfo {author}
		{\bibfnamefont {A.}~\bibnamefont {Ganin}}, \bibinfo {author} {\bibfnamefont
			{N.~J.}\ \bibnamefont {Pelc}}, \ and\ \bibinfo {author} {\bibfnamefont
			{G.~H.}\ \bibnamefont {Glover}},\ }\href {\doibase 10.1002/mrm.1910390218}
	{\bibfield  {journal} {\bibinfo  {journal} {Magnetic Resonance in Medicine}\
		}\textbf {\bibinfo {volume} {39}},\ \bibinfo {pages} {300} (\bibinfo {year}
		{1998})}\BibitemShut {NoStop}%
	\bibitem [{\citenamefont {Pajevic}\ and\ \citenamefont
		{Pierpaoli}(1999)}]{Pajevic99}%
	\BibitemOpen
	\bibfield  {author} {\bibinfo {author} {\bibfnamefont {S.}~\bibnamefont
			{Pajevic}}\ and\ \bibinfo {author} {\bibfnamefont {C.}~\bibnamefont
			{Pierpaoli}},\ }\href {\doibase
		10.1002/(SICI)1522-2594(199909)42:3<526::AID-MRM15>3.0.CO;2-J} {\bibfield
		{journal} {\bibinfo  {journal} {Magn Reson Med}\ }\textbf {\bibinfo {volume}
			{42}},\ \bibinfo {pages} {526} (\bibinfo {year} {1999})}\BibitemShut
	{NoStop}%
	\bibitem [{\citenamefont {Laun}\ \emph {et~al.}(2012)\citenamefont {Laun},
		\citenamefont {Kuder}, \citenamefont {Wetscherek}, \citenamefont
		{Stieltjes},\ and\ \citenamefont {Semmler}}]{Laun12}%
	\BibitemOpen
	\bibfield  {author} {\bibinfo {author} {\bibfnamefont {F.~B.}\ \bibnamefont
			{Laun}}, \bibinfo {author} {\bibfnamefont {T.~A.}\ \bibnamefont {Kuder}},
		\bibinfo {author} {\bibfnamefont {A.}~\bibnamefont {Wetscherek}}, \bibinfo
		{author} {\bibfnamefont {B.}~\bibnamefont {Stieltjes}}, \ and\ \bibinfo
		{author} {\bibfnamefont {W.}~\bibnamefont {Semmler}},\ }\href {\doibase
		10.1103/PhysRevE.86.021906} {\bibfield  {journal} {\bibinfo  {journal}
			{Physical Review E}\ }\textbf {\bibinfo {volume} {86}},\ \bibinfo {pages}
		{021906} (\bibinfo {year} {2012})}\BibitemShut {NoStop}%
	\bibitem [{\citenamefont {Moss}\ \emph {et~al.}(2025)\citenamefont {Moss},
		\citenamefont {Feiweier}, \citenamefont {Benitez},\ and\ \citenamefont
		{Jensen}}]{Moss25}%
	\BibitemOpen
	\bibfield  {author} {\bibinfo {author} {\bibfnamefont {H.~G.}\ \bibnamefont
			{Moss}}, \bibinfo {author} {\bibfnamefont {T.}~\bibnamefont {Feiweier}},
		\bibinfo {author} {\bibfnamefont {A.}~\bibnamefont {Benitez}}, \ and\
		\bibinfo {author} {\bibfnamefont {J.~H.}\ \bibnamefont {Jensen}},\ }\href
	{\doibase 10.1016/j.mri.2025.110399} {\bibfield  {journal} {\bibinfo
			{journal} {Magnetic Resonance Imaging}\ }\textbf {\bibinfo {volume} {120}},\
		\bibinfo {pages} {110399} (\bibinfo {year} {2025})}\BibitemShut {NoStop}%
	\bibitem [{\citenamefont {Cory}\ \emph {et~al.}(1990)\citenamefont {Cory},
		\citenamefont {Garroway},\ and\ \citenamefont {Miller}}]{Cory90b}%
	\BibitemOpen
	\bibfield  {author} {\bibinfo {author} {\bibfnamefont {D.~G.}\ \bibnamefont
			{Cory}}, \bibinfo {author} {\bibfnamefont {A.~N.}\ \bibnamefont {Garroway}},
		\ and\ \bibinfo {author} {\bibfnamefont {J.~B.}\ \bibnamefont {Miller}},\
	}\href@noop {} {\bibfield  {journal} {\bibinfo  {journal} {Polym Preprints}\
		}\textbf {\bibinfo {volume} {31}},\ \bibinfo {pages} {149} (\bibinfo {year}
		{1990})}\BibitemShut {NoStop}%
	\bibitem [{\citenamefont {Stepišnik}(1981)}]{Stepisnik81}%
	\BibitemOpen
	\bibfield  {author} {\bibinfo {author} {\bibfnamefont {J.}~\bibnamefont
			{Stepišnik}},\ }\href {\doibase 10.1016/0378-4363(81)90182-0} {\bibfield
		{journal} {\bibinfo  {journal} {Physica B+C}\ }\textbf {\bibinfo {volume}
			{104}},\ \bibinfo {pages} {350} (\bibinfo {year} {1981})}\BibitemShut
	{NoStop}%
	\bibitem [{\citenamefont {Chakwizira}\ \emph {et~al.}(2023)\citenamefont
		{Chakwizira}, \citenamefont {Westin}, \citenamefont {Brabec}, \citenamefont
		{Lasič}, \citenamefont {Knutsson}, \citenamefont {Szczepankiewicz},\ and\
		\citenamefont {Nilsson}}]{Chakwizira23}%
	\BibitemOpen
	\bibfield  {author} {\bibinfo {author} {\bibfnamefont {A.}~\bibnamefont
			{Chakwizira}}, \bibinfo {author} {\bibfnamefont {C.-F.}\ \bibnamefont
			{Westin}}, \bibinfo {author} {\bibfnamefont {J.}~\bibnamefont {Brabec}},
		\bibinfo {author} {\bibfnamefont {S.}~\bibnamefont {Lasič}}, \bibinfo
		{author} {\bibfnamefont {L.}~\bibnamefont {Knutsson}}, \bibinfo {author}
		{\bibfnamefont {F.}~\bibnamefont {Szczepankiewicz}}, \ and\ \bibinfo {author}
		{\bibfnamefont {M.}~\bibnamefont {Nilsson}},\ }\href {\doibase
		10.1002/nbm.4827} {\bibfield  {journal} {\bibinfo  {journal} {NMR in
				Biomedicine}\ }\textbf {\bibinfo {volume} {36}},\ \bibinfo {pages} {e4827}
		(\bibinfo {year} {2023})}\BibitemShut {NoStop}%
	\bibitem [{\citenamefont {Palombo}\ \emph {et~al.}(2026)\citenamefont
		{Palombo}, \citenamefont {Bodini}, \citenamefont {Grussu}, \citenamefont
		{Le~Bihan}, \citenamefont {Nilsson}, \citenamefont {Perez-Lopez},
		\citenamefont {Oei}, \citenamefont {Schoots}, \citenamefont {Smits},\ and\
		\citenamefont {Jelescu}}]{Palombo26}%
	\BibitemOpen
	\bibfield  {author} {\bibinfo {author} {\bibfnamefont {M.}~\bibnamefont
			{Palombo}}, \bibinfo {author} {\bibfnamefont {B.}~\bibnamefont {Bodini}},
		\bibinfo {author} {\bibfnamefont {F.}~\bibnamefont {Grussu}}, \bibinfo
		{author} {\bibfnamefont {D.}~\bibnamefont {Le~Bihan}}, \bibinfo {author}
		{\bibfnamefont {M.}~\bibnamefont {Nilsson}}, \bibinfo {author} {\bibfnamefont
			{R.}~\bibnamefont {Perez-Lopez}}, \bibinfo {author} {\bibfnamefont
			{E.~H.~G.}\ \bibnamefont {Oei}}, \bibinfo {author} {\bibfnamefont {I.~G.}\
			\bibnamefont {Schoots}}, \bibinfo {author} {\bibfnamefont {M.}~\bibnamefont
			{Smits}}, \ and\ \bibinfo {author} {\bibfnamefont {I.~O.}\ \bibnamefont
			{Jelescu}},\ }\href {\doibase 10.1007/s00330-025-12033-x} {\bibfield
		{journal} {\bibinfo  {journal} {European Radiology}\ }\textbf {\bibinfo
			{volume} {36}},\ \bibinfo {pages} {2198} (\bibinfo {year}
		{2026})}\BibitemShut {NoStop}%
	\bibitem [{\citenamefont {Jelescu}\ \emph {et~al.}(2025)\citenamefont
		{Jelescu}, \citenamefont {Grussu}, \citenamefont {Ianus}, \citenamefont
		{Hansen}, \citenamefont {Barrett}, \citenamefont {Aggarwal}, \citenamefont
		{Michielse}, \citenamefont {Nasrallah}, \citenamefont {Syeda}, \citenamefont
		{Wang}, \citenamefont {Veraart}, \citenamefont {Roebroeck}, \citenamefont
		{Bagdasarian}, \citenamefont {Eichner}, \citenamefont {Sepehrband},
		\citenamefont {Zimmermann}, \citenamefont {Soustelle}, \citenamefont
		{Bowman}, \citenamefont {Tendler}, \citenamefont {Hertanu}, \citenamefont
		{Jeurissen}, \citenamefont {Verhoye}, \citenamefont {Frydman}, \citenamefont
		{van~de Looij}, \citenamefont {Hike}, \citenamefont {Dunn}, \citenamefont
		{Miller}, \citenamefont {Landman}, \citenamefont {Shemesh}, \citenamefont
		{Anderson}, \citenamefont {McKinnon}, \citenamefont {Farquharson},
		\citenamefont {Dell'Acqua}, \citenamefont {Pierpaoli}, \citenamefont
		{Drobnjak}, \citenamefont {Leemans}, \citenamefont {Harkins}, \citenamefont
		{Descoteaux}, \citenamefont {Xu}, \citenamefont {Huang}, \citenamefont
		{Santin}, \citenamefont {Grant}, \citenamefont {Obenaus}, \citenamefont
		{Kim}, \citenamefont {Wu}, \citenamefont {Le~Bihan}, \citenamefont
		{Blackband}, \citenamefont {Ciobanu}, \citenamefont {Fieremans},
		\citenamefont {Bai}, \citenamefont {Leergaard}, \citenamefont {Zhang},
		\citenamefont {Dyrby}, \citenamefont {Johnson}, \citenamefont {Cohen-Adad},
		\citenamefont {Budde},\ and\ \citenamefont {Schilling}}]{Schilling25}%
	\BibitemOpen
	\bibfield  {author} {\bibinfo {author} {\bibfnamefont {I.~O.}\ \bibnamefont
			{Jelescu}}, \bibinfo {author} {\bibfnamefont {F.}~\bibnamefont {Grussu}},
		\bibinfo {author} {\bibfnamefont {A.}~\bibnamefont {Ianus}}, \bibinfo
		{author} {\bibfnamefont {B.}~\bibnamefont {Hansen}}, \bibinfo {author}
		{\bibfnamefont {R.~L.~C.}\ \bibnamefont {Barrett}}, \bibinfo {author}
		{\bibfnamefont {M.}~\bibnamefont {Aggarwal}}, \bibinfo {author}
		{\bibfnamefont {S.}~\bibnamefont {Michielse}}, \bibinfo {author}
		{\bibfnamefont {F.}~\bibnamefont {Nasrallah}}, \bibinfo {author}
		{\bibfnamefont {W.}~\bibnamefont {Syeda}}, \bibinfo {author} {\bibfnamefont
			{N.}~\bibnamefont {Wang}}, \bibinfo {author} {\bibfnamefont {J.}~\bibnamefont
			{Veraart}}, \bibinfo {author} {\bibfnamefont {A.}~\bibnamefont {Roebroeck}},
		\bibinfo {author} {\bibfnamefont {A.~F.}\ \bibnamefont {Bagdasarian}},
		\bibinfo {author} {\bibfnamefont {C.}~\bibnamefont {Eichner}}, \bibinfo
		{author} {\bibfnamefont {F.}~\bibnamefont {Sepehrband}}, \bibinfo {author}
		{\bibfnamefont {J.}~\bibnamefont {Zimmermann}}, \bibinfo {author}
		{\bibfnamefont {L.}~\bibnamefont {Soustelle}}, \bibinfo {author}
		{\bibfnamefont {C.}~\bibnamefont {Bowman}}, \bibinfo {author} {\bibfnamefont
			{B.~C.}\ \bibnamefont {Tendler}}, \bibinfo {author} {\bibfnamefont
			{A.}~\bibnamefont {Hertanu}}, \bibinfo {author} {\bibfnamefont
			{B.}~\bibnamefont {Jeurissen}}, \bibinfo {author} {\bibfnamefont
			{M.}~\bibnamefont {Verhoye}}, \bibinfo {author} {\bibfnamefont
			{L.}~\bibnamefont {Frydman}}, \bibinfo {author} {\bibfnamefont
			{Y.}~\bibnamefont {van~de Looij}}, \bibinfo {author} {\bibfnamefont
			{D.}~\bibnamefont {Hike}}, \bibinfo {author} {\bibfnamefont {J.~F.}\
			\bibnamefont {Dunn}}, \bibinfo {author} {\bibfnamefont {K.}~\bibnamefont
			{Miller}}, \bibinfo {author} {\bibfnamefont {B.~A.}\ \bibnamefont {Landman}},
		\bibinfo {author} {\bibfnamefont {N.}~\bibnamefont {Shemesh}}, \bibinfo
		{author} {\bibfnamefont {A.}~\bibnamefont {Anderson}}, \bibinfo {author}
		{\bibfnamefont {E.}~\bibnamefont {McKinnon}}, \bibinfo {author}
		{\bibfnamefont {S.}~\bibnamefont {Farquharson}}, \bibinfo {author}
		{\bibfnamefont {F.}~\bibnamefont {Dell'Acqua}}, \bibinfo {author}
		{\bibfnamefont {C.}~\bibnamefont {Pierpaoli}}, \bibinfo {author}
		{\bibfnamefont {I.}~\bibnamefont {Drobnjak}}, \bibinfo {author}
		{\bibfnamefont {A.}~\bibnamefont {Leemans}}, \bibinfo {author} {\bibfnamefont
			{K.~D.}\ \bibnamefont {Harkins}}, \bibinfo {author} {\bibfnamefont
			{M.}~\bibnamefont {Descoteaux}}, \bibinfo {author} {\bibfnamefont
			{D.}~\bibnamefont {Xu}}, \bibinfo {author} {\bibfnamefont {H.}~\bibnamefont
			{Huang}}, \bibinfo {author} {\bibfnamefont {M.~D.}\ \bibnamefont {Santin}},
		\bibinfo {author} {\bibfnamefont {S.~C.}\ \bibnamefont {Grant}}, \bibinfo
		{author} {\bibfnamefont {A.}~\bibnamefont {Obenaus}}, \bibinfo {author}
		{\bibfnamefont {G.~S.}\ \bibnamefont {Kim}}, \bibinfo {author} {\bibfnamefont
			{D.}~\bibnamefont {Wu}}, \bibinfo {author} {\bibfnamefont {D.}~\bibnamefont
			{Le~Bihan}}, \bibinfo {author} {\bibfnamefont {S.~J.}\ \bibnamefont
			{Blackband}}, \bibinfo {author} {\bibfnamefont {L.}~\bibnamefont {Ciobanu}},
		\bibinfo {author} {\bibfnamefont {E.}~\bibnamefont {Fieremans}}, \bibinfo
		{author} {\bibfnamefont {R.}~\bibnamefont {Bai}}, \bibinfo {author}
		{\bibfnamefont {T.~B.}\ \bibnamefont {Leergaard}}, \bibinfo {author}
		{\bibfnamefont {J.}~\bibnamefont {Zhang}}, \bibinfo {author} {\bibfnamefont
			{T.~B.}\ \bibnamefont {Dyrby}}, \bibinfo {author} {\bibfnamefont {G.~A.}\
			\bibnamefont {Johnson}}, \bibinfo {author} {\bibfnamefont {J.}~\bibnamefont
			{Cohen-Adad}}, \bibinfo {author} {\bibfnamefont {M.~D.}\ \bibnamefont
			{Budde}}, \ and\ \bibinfo {author} {\bibfnamefont {K.~G.}\ \bibnamefont
			{Schilling}},\ }\href {\doibase 10.1002/mrm.30429} {\bibfield  {journal}
		{\bibinfo  {journal} {Magnetic Resonance in Medicine}\ }\textbf {\bibinfo
			{volume} {93}},\ \bibinfo {pages} {2507} (\bibinfo {year}
		{2025})}\BibitemShut {NoStop}%
	\bibitem [{\citenamefont {Schilling}\ \emph {et~al.}(2025)\citenamefont
		{Schilling}, \citenamefont {Grussu}, \citenamefont {Ianus}, \citenamefont
		{Hansen}, \citenamefont {Howard}, \citenamefont {Barrett}, \citenamefont
		{Aggarwal}, \citenamefont {Michielse}, \citenamefont {Nasrallah},
		\citenamefont {Syeda}, \citenamefont {Wang}, \citenamefont {Veraart},
		\citenamefont {Roebroeck}, \citenamefont {Bagdasarian}, \citenamefont
		{Eichner}, \citenamefont {Sepehrband}, \citenamefont {Zimmermann},
		\citenamefont {Soustelle}, \citenamefont {Bowman}, \citenamefont {Tendler},
		\citenamefont {Hertanu}, \citenamefont {Jeurissen}, \citenamefont {Verhoye},
		\citenamefont {Frydman}, \citenamefont {van~de Looij}, \citenamefont {Hike},
		\citenamefont {Dunn}, \citenamefont {Miller}, \citenamefont {Landman},
		\citenamefont {Shemesh}, \citenamefont {Anderson}, \citenamefont {McKinnon},
		\citenamefont {Farquharson}, \citenamefont {Dell'Acqua}, \citenamefont
		{Pierpaoli}, \citenamefont {Drobnjak}, \citenamefont {Leemans}, \citenamefont
		{Harkins}, \citenamefont {Descoteaux}, \citenamefont {Xu}, \citenamefont
		{Huang}, \citenamefont {Santin}, \citenamefont {Grant}, \citenamefont
		{Obenaus}, \citenamefont {Kim}, \citenamefont {Wu}, \citenamefont {Le~Bihan},
		\citenamefont {Blackband}, \citenamefont {Ciobanu}, \citenamefont
		{Fieremans}, \citenamefont {Bai}, \citenamefont {Leergaard}, \citenamefont
		{Zhang}, \citenamefont {Dyrby}, \citenamefont {Johnson}, \citenamefont
		{Cohen-Adad}, \citenamefont {Budde},\ and\ \citenamefont
		{Jelescu}}]{Jelescu25}%
	\BibitemOpen
	\bibfield  {author} {\bibinfo {author} {\bibfnamefont {K.~G.}\ \bibnamefont
			{Schilling}}, \bibinfo {author} {\bibfnamefont {F.}~\bibnamefont {Grussu}},
		\bibinfo {author} {\bibfnamefont {A.}~\bibnamefont {Ianus}}, \bibinfo
		{author} {\bibfnamefont {B.}~\bibnamefont {Hansen}}, \bibinfo {author}
		{\bibfnamefont {A.~F.~D.}\ \bibnamefont {Howard}}, \bibinfo {author}
		{\bibfnamefont {R.~L.~C.}\ \bibnamefont {Barrett}}, \bibinfo {author}
		{\bibfnamefont {M.}~\bibnamefont {Aggarwal}}, \bibinfo {author}
		{\bibfnamefont {S.}~\bibnamefont {Michielse}}, \bibinfo {author}
		{\bibfnamefont {F.}~\bibnamefont {Nasrallah}}, \bibinfo {author}
		{\bibfnamefont {W.}~\bibnamefont {Syeda}}, \bibinfo {author} {\bibfnamefont
			{N.}~\bibnamefont {Wang}}, \bibinfo {author} {\bibfnamefont {J.}~\bibnamefont
			{Veraart}}, \bibinfo {author} {\bibfnamefont {A.}~\bibnamefont {Roebroeck}},
		\bibinfo {author} {\bibfnamefont {A.~F.}\ \bibnamefont {Bagdasarian}},
		\bibinfo {author} {\bibfnamefont {C.}~\bibnamefont {Eichner}}, \bibinfo
		{author} {\bibfnamefont {F.}~\bibnamefont {Sepehrband}}, \bibinfo {author}
		{\bibfnamefont {J.}~\bibnamefont {Zimmermann}}, \bibinfo {author}
		{\bibfnamefont {L.}~\bibnamefont {Soustelle}}, \bibinfo {author}
		{\bibfnamefont {C.}~\bibnamefont {Bowman}}, \bibinfo {author} {\bibfnamefont
			{B.~C.}\ \bibnamefont {Tendler}}, \bibinfo {author} {\bibfnamefont
			{A.}~\bibnamefont {Hertanu}}, \bibinfo {author} {\bibfnamefont
			{B.}~\bibnamefont {Jeurissen}}, \bibinfo {author} {\bibfnamefont
			{M.}~\bibnamefont {Verhoye}}, \bibinfo {author} {\bibfnamefont
			{L.}~\bibnamefont {Frydman}}, \bibinfo {author} {\bibfnamefont
			{Y.}~\bibnamefont {van~de Looij}}, \bibinfo {author} {\bibfnamefont
			{D.}~\bibnamefont {Hike}}, \bibinfo {author} {\bibfnamefont {J.~F.}\
			\bibnamefont {Dunn}}, \bibinfo {author} {\bibfnamefont {K.}~\bibnamefont
			{Miller}}, \bibinfo {author} {\bibfnamefont {B.~A.}\ \bibnamefont {Landman}},
		\bibinfo {author} {\bibfnamefont {N.}~\bibnamefont {Shemesh}}, \bibinfo
		{author} {\bibfnamefont {A.}~\bibnamefont {Anderson}}, \bibinfo {author}
		{\bibfnamefont {E.}~\bibnamefont {McKinnon}}, \bibinfo {author}
		{\bibfnamefont {S.}~\bibnamefont {Farquharson}}, \bibinfo {author}
		{\bibfnamefont {F.}~\bibnamefont {Dell'Acqua}}, \bibinfo {author}
		{\bibfnamefont {C.}~\bibnamefont {Pierpaoli}}, \bibinfo {author}
		{\bibfnamefont {I.}~\bibnamefont {Drobnjak}}, \bibinfo {author}
		{\bibfnamefont {A.}~\bibnamefont {Leemans}}, \bibinfo {author} {\bibfnamefont
			{K.~D.}\ \bibnamefont {Harkins}}, \bibinfo {author} {\bibfnamefont
			{M.}~\bibnamefont {Descoteaux}}, \bibinfo {author} {\bibfnamefont
			{D.}~\bibnamefont {Xu}}, \bibinfo {author} {\bibfnamefont {H.}~\bibnamefont
			{Huang}}, \bibinfo {author} {\bibfnamefont {M.~D.}\ \bibnamefont {Santin}},
		\bibinfo {author} {\bibfnamefont {S.~C.}\ \bibnamefont {Grant}}, \bibinfo
		{author} {\bibfnamefont {A.}~\bibnamefont {Obenaus}}, \bibinfo {author}
		{\bibfnamefont {G.~S.}\ \bibnamefont {Kim}}, \bibinfo {author} {\bibfnamefont
			{D.}~\bibnamefont {Wu}}, \bibinfo {author} {\bibfnamefont {D.}~\bibnamefont
			{Le~Bihan}}, \bibinfo {author} {\bibfnamefont {S.~J.}\ \bibnamefont
			{Blackband}}, \bibinfo {author} {\bibfnamefont {L.}~\bibnamefont {Ciobanu}},
		\bibinfo {author} {\bibfnamefont {E.}~\bibnamefont {Fieremans}}, \bibinfo
		{author} {\bibfnamefont {R.}~\bibnamefont {Bai}}, \bibinfo {author}
		{\bibfnamefont {T.~B.}\ \bibnamefont {Leergaard}}, \bibinfo {author}
		{\bibfnamefont {J.}~\bibnamefont {Zhang}}, \bibinfo {author} {\bibfnamefont
			{T.~B.}\ \bibnamefont {Dyrby}}, \bibinfo {author} {\bibfnamefont {G.~A.}\
			\bibnamefont {Johnson}}, \bibinfo {author} {\bibfnamefont {J.}~\bibnamefont
			{Cohen-Adad}}, \bibinfo {author} {\bibfnamefont {M.~D.}\ \bibnamefont
			{Budde}}, \ and\ \bibinfo {author} {\bibfnamefont {I.~O.}\ \bibnamefont
			{Jelescu}},\ }\href {\doibase 10.1002/mrm.30435} {\bibfield  {journal}
		{\bibinfo  {journal} {Magnetic Resonance in Medicine}\ }\textbf {\bibinfo
			{volume} {93}},\ \bibinfo {pages} {2535} (\bibinfo {year}
		{2025})}\BibitemShut {NoStop}%
	\bibitem [{\citenamefont {{\"O}zarslan}\ and\ \citenamefont
		{Herberthson}(2021)}]{Ozarslan22ARXIVdemystifying}%
	\BibitemOpen
	\bibfield  {author} {\bibinfo {author} {\bibfnamefont {E.}~\bibnamefont
			{{\"O}zarslan}}\ and\ \bibinfo {author} {\bibfnamefont {M.}~\bibnamefont
			{Herberthson}},\ }\href@noop {} {\enquote {\bibinfo {title} {Demystifying
				magnetic resonance measurements of the true diffusion propagator},}\ }
	(\bibinfo {year} {2021}),\ \Eprint {http://arxiv.org/abs/2112.15584}
	{arXiv:2112.15584} \BibitemShut {NoStop}%
\end{thebibliography}

%

\end{document}